\documentclass[reprint,prx,aps,twocolumn,superscriptaddress,10pt]{revtex4-2}

\usepackage{amsmath}              % equation environments
\usepackage{amssymb}              % extra math symbols
\usepackage{physics}              % physics notation
\usepackage{siunitx}              % units
\usepackage[version=4]{mhchem}    % chemical formulas

\usepackage{graphicx}             % include figure files

\usepackage[dvipsnames]{xcolor}   % colors

\usepackage[
    colorlinks  = true,
    citecolor   = blue,
    linkcolor   = blue,
    urlcolor    = blue,
    anchorcolor = blue,
    breaklinks  = true
]{hyperref}                       % hypertext links

\begin{document}

% ----- Title -----
\title{Optical excitations in twisted bilayer \ce{MoTe2}:\\from exciton-polarons in Chern bands to topological excitons}

\def\ETHa{Institute for Quantum Electronics, ETH Z\"urich, 8093 Z\"urich, Switzerland}
\def\MPI{Max Planck Institute for Chemical Physics of Solids, 01187 Dresden, Germany}
\def\Ten{Department of Physics and Astronomy, University of Tennessee, Knoxville, Tennessee 37996, USA}

\author{Zheng Liu}
\affiliation{\ETHa}
\author{Haydn S. Adlong}
\affiliation{\ETHa}
\author{Olivier Huber}
\affiliation{\ETHa}
\author{Kilian Kuhlbrodt}
\affiliation{\ETHa}
\author{Ning Mao}
\affiliation{\MPI}
\author{Yang Zhang}
\affiliation{\Ten}
\author{Arthur Christianen}
\affiliation{\ETHa}
\author{Ataç İmamoğlu}
\affiliation{\ETHa}

\date{\today}

\begin{abstract}

The discovery of fractional Chern insulators in twisted bilayer \ce{MoTe2} (t\ce{MoTe2}) established this material system as a unique platform for exploring the interplay between topology and strong correlations. Although excitonic excitations have been used to identify correlated states in t\ce{MoTe2}, the striking features of optical resonances as a function of displacement field and filling factor were previously not identified. Here, we develop a theoretical framework that accounts for the complex optical excitation spectrum of t\ce{MoTe2}, by solving the interacting two-body problem in the electron and hole moiré bands. We find that the hybridization between intralayer and interlayer excitons is key to explaining the displacement-field dependence of the exciton resonances at charge neutrality. Using the Chevy ansatz to describe the dressing of excitons by particle--hole excitations out of the integer Chern insulator state, we obtain qualitative agreement with the experimentally observed exciton-polaron spectra. Moreover, we predict that the application of a displacement field that tunes the interlayer exciton into resonance with the intralayer exciton leads to the formation of topological exciton bands. Our calculations show that the lowest exciton band at a twist angle \(\theta\approx 3.0\unit{\degree}\) exhibits a bandwidth less than \(1~\unit{\meV}\) and a smooth Berry curvature distribution throughout the moiré Brillouin zone. Our findings suggest that t\ce{MoTe2} is also an ideal platform for exploring correlated excitonic states such as bosonic fractional Chern insulators.

\end{abstract}

\maketitle

\section{Introduction}
\label{sec:intro}

Twisted bilayer \ce{MoTe2} (t\ce{MoTe2}) has emerged as a highly tunable moiré platform for topological and strongly correlated physics. It features flat moiré bands with valley-contrasting Chern numbers \cite{wu2019topological,wang2024fractional}, enabling correlated ferromagnetic phases and fractional Chern insulating (FCI) states at zero magnetic field \cite{neupert2011fractional,anderson2023programming,cai2023signatures,zeng2023thermodynamic,park2023observation,xu2023observation,holtzmann2026optical,huber2026optical,cai2026optical}. A unique strength of this system is that it allows optical spectroscopy, which provides a complementary probe of the band structure, topology, and many-body correlations, in addition to transport measurements \cite{tang2020simulation,regan2020mott,shimazaki2020strongly}. In particular, the sharp blueshifts (cusps) of the attractive exciton-polaron resonance and their dispersion as a function of the out-of-plane magnetic field have been used to determine the Chern numbers of the underlying incompressible states \cite{cai2023signatures,huber2026optical}. Beyond the association of the cusps with incompressible states and the magnetic dichroism originating from spontaneous spin--valley polarization of itinerant holes, the complex optical excitation spectra of t\ce{MoTe2} remain largely unexplained. Understanding the hybridization between intralayer and interlayer excitons, as well as the interactions between excitons and doped carriers, is therefore crucial for interpreting the experimentally observed spectra and extracting information about the underlying correlated electronic states.

\begin{figure}
    \centering
    \includegraphics[width=1\linewidth]{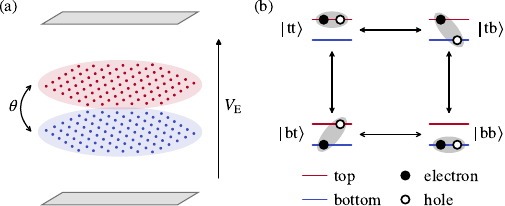}
    \caption{(a) Schematic of the device. The two \ce{MoTe2} layers, twisted by an angle \(\theta\), lie between a top and a bottom gate, which control the displacement field and the filling factor through the gate voltages \(V_{\text{E}}\) and \(V_{\mu}\) (not shown), respectively. The arrow shows the direction of the electric field for \(V_{\text{E}}>0\). (b) The four layer configurations of the exciton, where t and b denote the top and bottom layers and the first (second) letter of states such as \(\ket{\text{bt}}\) denotes the layer of the electron (hole). Horizontal and vertical arrows denote hole and electron tunneling between the layers, respectively.}
    \label{fig:overview_schematic}
\end{figure}

Here, we present a comprehensive analysis of the optical excitation spectrum of t\ce{MoTe2} as a function of both the displacement field and the filling factor, which are controlled by the gate voltages \(V_{\text{E}}\) and \(V_{\mu}\), respectively [Fig.~\hyperref[fig:overview_schematic]{\ref*{fig:overview_schematic}(a)}]. To this end, we first solve the exciton two-body problem in the electron and hole moiré bands obtained from density functional theory (DFT) calculations \cite{mao2024transfer}. We find that the strong interlayer tunneling of electrons and holes [Fig.~\hyperref[fig:overview_schematic]{\ref*{fig:overview_schematic}(b)}] hybridizes the intralayer excitons in the bottom and top layers at small \(V_{\text{E}}\): their symmetric superposition is optically bright and lies above the antisymmetric, dark superposition. The finite isotropic strain difference between the two layers, which is generic to homobilayer devices \cite{conley2013bandgap}, mixes the two superpositions and gives the dark one a small oscillator strength.

To explain the exciton-polaron spectra in the hole-doped regime, we use the Chevy ansatz \cite{chevy2006universal,amelio2024polaron} to capture the interactions between layer-hybridized excitons and holes. Although optical excitation only probes bright exciton states with nearly zero center-of-mass (COM) momentum inside the light cone, i.e., around the \(\boldsymbol{\gamma}\) point of the moiré Brillouin zone (MBZ), exciton--hole interactions lead to scattering of excitons to finite-momentum states in several moiré exciton bands \cite{wu2017topological,yu2017moire,seyler2019signatures,tran2019evidence,jin2019observation,alexeev2019resonantly}. Consequently, capturing the exciton-polaron spectra requires extending the two-body calculation to obtain the exciton band structure over the entire MBZ. Since the internal motion of the tightly bound 1s exciton is only weakly affected by the moiré potential, the low-energy bands are well described by an effective exciton continuum model. In this model, the COM motion of the exciton is subject to a moiré potential with tunneling between layer configurations, while the internal structure of the exciton enters only through the model parameters. We treat the holes as non-interacting for the \(\nu=-1\) integer Chern insulator state, where hole--hole interactions do not qualitatively change the spectra, and reproduce the main features of the experimental observations. Remarkably, our model also accounts for previously observed resonances at smaller filling \cite{huber2026optical}, which had defied a simple explanation.

The hybridization between intralayer and interlayer excitons, which governs the optical spectra at small \(V_{\text{E}}\), also gives rise to topological exciton bands at larger \(V_{\text{E}}\). Applying \(V_{\text{E}}\) tunes the interlayer exciton into resonance with the intralayer exciton \cite{shimazaki2020strongly}, where interlayer tunneling leads to their strong hybridization. We find that the combination of finite strain and the valley Zeeman effect induced by an out-of-plane magnetic field \(B\approx 15~\unit{\tesla}\) ensures that the lowest exciton band is an isolated Chern band. Using the exciton continuum model, we map out the topological phase diagram as a function of the twist angle \(\theta\) and voltage \(V_{\text{E}}\) and identify a regime in which this exciton Chern band is flat and separated from higher-energy bands by a gap larger than its bandwidth. Because the hybridization varies smoothly across the MBZ, the Berry curvature of this band is smoothly distributed. These results identify t\ce{MoTe2} as a promising tunable platform for exploring topological exciton states \cite{wu2017topological,xie2024long,froese2025topological,zeng2025topological}.

This paper is organized as follows. In Sec.~\ref{sec:spectra}, we calculate the exciton spectra from the two-body problem and interpret their main features using a reduced four-level model. In Sec.~\ref{sec:bands}, we present the exciton bands and introduce the exciton continuum model that reproduces them. In Sec.~\ref{sec:polaron}, we calculate the exciton-polaron spectra as functions of the displacement field and the filling factor, and compare them with the experimental spectra. In Sec.~\ref{sec:topology}, we show that the lowest exciton band becomes topological near the resonance between the intralayer and interlayer excitons, and map out the phase diagram. Finally, in Sec.~\ref{sec:outlook}, we summarize our results and discuss future directions. Details of the calculations and the experiment are given in the appendices.

\section{Exciton spectra}
\label{sec:spectra}

To obtain the exciton spectra, we first solve the two-body problem for an electron and a hole in t\ce{MoTe2}. The exciton two-body Hamiltonian is built from the single-particle Hamiltonians of the electron and hole, together with the electron--hole interaction, which consists of the direct and exchange terms. The single-particle Hamiltonians are based on a continuum model for t\ce{MoTe2}, including the kinetic terms, the moiré potentials, and the interlayer tunneling \cite{wu2019topological}. The out-of-plane displacement field is included through the voltage \(V_{\text{E}}\), defined as the potential-energy difference between the two layers. The parameters of the electron and hole Hamiltonians (Table~\ref{tab:params_e_h}) are obtained from DFT calculations of the conduction and valence bands, respectively \cite{mao2024transfer}. The electron--hole interaction is described by a generalized Rytova--Keldysh potential \cite{rytova1967screened,keldysh1979coulomb,wagner2025feshbach} derived from Poisson's equation for two identical transition metal dichalcogenide (TMD) layers, with separate intralayer and interlayer forms depending on whether the electron and hole are in the same or different layers. In this section, we focus on the resulting exciton spectra; the details of the calculation are given in Appendix~\ref{app:exciton}.

\begin{figure}
    \centering
    \includegraphics[width=1\linewidth]{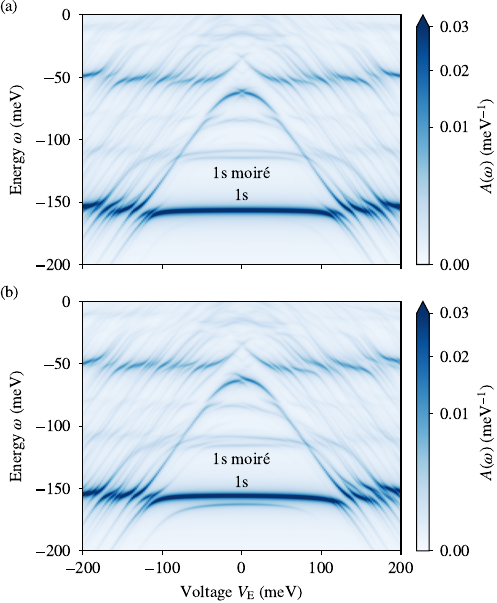}
    \caption{Calculated exciton spectra \(A(\omega)\) at (a) \(S=0\) and (b) \(S=4~\unit{\meV}\) as a function of the voltage \(V_{\text{E}}\). The labels mark the 1s exciton and 1s moiré exciton resonances.}
    \label{fig:exciton_spectra}
\end{figure}

\begin{figure}
    \centering
    \includegraphics[width=1\linewidth]{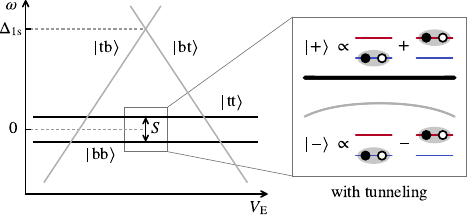}
    \caption{Left: energies of the four layer configurations of the 1s exciton without tunneling as a function of the voltage \(V_{\text{E}}\). The energy \(\omega\) is measured from \(E_{\text{intra}}\), the mean energy of the two intralayer excitons. The intralayer excitons \(\ket{\text{bb}}\) and \(\ket{\text{tt}}\) are split by the strain-induced splitting \(S\) and do not depend on \(V_{\text{E}}\), while the interlayer excitons \(\ket{\text{bt}}\) and \(\ket{\text{tb}}\) shift linearly with \(V_{\text{E}}\) in opposite directions and cross at \(V_{\text{E}}=0\), at an energy \(\Delta_{\text{1s}}\) above \(E_{\text{intra}}\). Right: detailed view of the boxed region \(\abs{V_{\text{E}}}\ll\Delta_{\text{1s}}\) with tunneling, which hybridizes \(\ket{\text{bb}}\) and \(\ket{\text{tt}}\) into the states \(\ket{\pm}\propto\ket{\text{bb}}\pm\ket{\text{tt}}\) for small \(S\). The thickness of the lines indicates the oscillator strength: the upper branch is much brighter than the lower branch.}
    \label{fig:exciton_schematic}
\end{figure}

In most homobilayer devices, the exciton resonance energy of the two TMD monolayers varies by as much as \(10~\unit{\meV}\) even when the layers are separated by a few layers of hexagonal boron nitride (hBN): this energy difference has been attributed to different isotropic strain, presumably introduced during the stacking process. We include this layer-contrasting isotropic strain as an energy splitting \(S\) between the intralayer excitons in the bottom and top layers, and neglect the strain-induced modification of the electron and hole band structures. This splitting plays an important role throughout this work.

We calculate the exciton spectra from the spectral function
\begin{equation}
    A(\omega)=-\frac{1}{\pi}\Im\sum_{n}\frac{\lvert\bra{n}X_{\text{opt}}^{\dagger}\ket{0}\rvert^{2}}{\omega-E_{n}+i0^{+}},
    \label{eq:A_exciton}
\end{equation}
where \(E_{n}\) and \(\ket{n}\) are the eigenenergies and eigenstates of the two-body Hamiltonian, and \(X_{\text{opt}}^{\dagger}\) creates the optically injected exciton. Since the interlayer distance of t\ce{MoTe2} is negligible compared with the optical wavelength, the optical field couples to both layers with nearly the same phase and creates the symmetric superposition of the intralayer excitons with zero COM momentum in the two layers. The oscillator strength of the eigenstate \(\ket{n}\) is given by \(\lvert\bra{n}X_{\text{opt}}^{\dagger}\ket{0}\rvert^{2}\). In the calculated spectra, the resonances are broadened by a Lorentzian of width \(\eta\).

The exciton spectra at \(S=0\) and \(S=4~\unit{\meV}\) as a function of the voltage \(V_{\text{E}}\) are shown in Figs.~\hyperref[fig:exciton_spectra]{\ref*{fig:exciton_spectra}(a)} and \hyperref[fig:exciton_spectra]{\ref*{fig:exciton_spectra}(b)}, respectively. Here, the resonances that have a weak dependence on \(V_{\text{E}}\) correspond to intralayer excitons, whereas resonances shifting linearly with \(V_{\text{E}}\) correspond to interlayer excitons. The different intralayer excitons can be identified based on their binding energies, i.e., the eigenenergies of the relative-motion Hamiltonian (see Appendix~\ref{app:exciton}). In the figure, ``1s'' denotes the intralayer exciton state with zero angular momentum and the largest binding energy of around \(150~\unit{\meV}\); ``1s moiré'' denotes the 1s exciton state with COM momentum mainly at the first-shell moiré reciprocal lattice vectors, which is folded back to the \(\boldsymbol{\gamma}\) point in the presence of the moiré potential.

As a consequence of the strain, the lowest-energy 1s exciton resonance at small \(\abs{V_{\text{E}}}\) appears as a doublet at \(S=4~\unit{\meV}\) [Fig.~\hyperref[fig:exciton_spectra]{\ref*{fig:exciton_spectra}(b)}], whereas it remains a single resonance at \(S=0\) [Fig.~\hyperref[fig:exciton_spectra]{\ref*{fig:exciton_spectra}(a)}]. For the 1s exciton doublet, we find that as \(\abs{V_{\text{E}}}\) increases, the upper branch remains nearly flat in energy, while the lower branch develops a curved dispersion. More strikingly, we find that the upper branch is significantly brighter than the lower branch.

\begin{figure}
    \centering
    \includegraphics[width=1\linewidth]{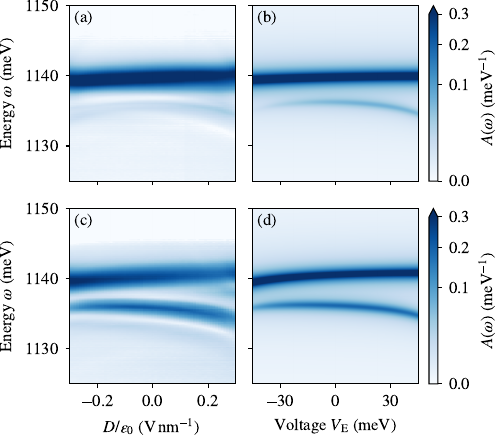}
    \caption{Comparison between experiment and the fitted four-level model. (a),(c) Experimental resonance fluorescence (RF) spectra as a function of the displacement field \(D/\varepsilon_{0}\), measured at two different spots on the sample and normalized to unit integrated intensity at each displacement field, shown on the same color scale as the calculated spectra. (b),(d) Calculated exciton spectra \(A(\omega)\) from the four-level model as a function of the voltage \(V_{\text{E}}\), using spot-dependent parameters \((S, t_{\text{e}}, t_{\text{h}})=(2,6,9.5)~\unit{\meV}\) and \((4,4,9)~\unit{\meV}\), respectively. The faint additional features in (c) are likely weak duplicates of the main peaks, arising from two regions of the sample within the same optical spot.}
    \label{fig:exciton_spectra_4level}
\end{figure}

These features can be understood from a reduced four-level model (Fig.~\ref{fig:exciton_schematic}) in the basis of the intralayer 1s excitons \(\ket{\text{bb}}\) and \(\ket{\text{tt}}\) and the interlayer 1s excitons \(\ket{\text{bt}}\) and \(\ket{\text{tb}}\), where the first (second) letter denotes the layer of the electron (hole), with b (t) the bottom (top) layer. In this model, the energies of the intralayer (interlayer) excitons are given by \(E_{\text{intra}}\mp S/2\) (\(E_{\text{intra}}+\Delta_{\text{1s}}\mp V_{\text{E}}\)). The intralayer and interlayer excitons are coupled by electron and hole tunneling \(t_{\text{e}}\) and \(-t_{\text{h}}\), with \(t_{\text{e}}\) and \(t_{\text{h}}\) taken to be real and positive. The opposite signs of the electron and hole tunneling are chosen such that the bright symmetric state lies above the dark antisymmetric state, consistent with the experimental spectra. The full Hamiltonian of this model is given in Appendix~\ref{app:four_level}. Since the interlayer excitons have a much higher energy than the intralayer excitons in the regime \(\abs{V_{\text{E}}}\ll\Delta_{\text{1s}}\), with \(\Delta_{\text{1s}}\gg t_{\text{e}},t_{\text{h}}\), they can be eliminated by Löwdin partitioning \cite{lowdin1951note,lowdin1962studies}, leaving an effective coupling between \(\ket{\text{bb}}\) and \(\ket{\text{tt}}\) via second-order tunneling through them.

In the \(\{\ket{\text{bb}},\ket{\text{tt}}\}\) basis, the resulting effective Hamiltonian takes the form
\begin{equation}
    \mathcal{H}_{\text{eff}}\approx\mqty(E_{\text{intra}}-\delta E-S/2 & t_{\text{eff}} \\ t_{\text{eff}} & E_{\text{intra}}-\delta E+S/2),
\end{equation}
where \(\delta E\) is the energy shift arising from the level repulsion by the interlayer excitons, and \(t_{\text{eff}}\) is the effective coupling (see Appendix~\ref{app:four_level}). At \(S=0\), its eigenenergies and eigenstates are
\begin{equation}
    E_{\pm}\approx E_{\text{intra}}-\frac{\Delta_{\text{1s}}}{\Delta_{\text{1s}}^{2}-V_{\text{E}}^{2}}(t_{\text{e}}\mp t_{\text{h}})^{2},
\end{equation}
\begin{equation}
    \ket{\pm}\approx\frac{1}{\sqrt{2}}(\ket{\text{bb}}\pm\ket{\text{tt}}).
\end{equation}
For comparable \(t_{\text{e}}\) and \(t_{\text{h}}\), the upper branch \(E_{+}\) remains nearly at \(E_{\text{intra}}\), whereas the lower branch \(E_{-}\) bends downward as \(\abs{V_{\text{E}}}\) increases, since the energy of one of the interlayer excitons approaches that of the intralayer excitons, enhancing the second-order tunneling.

As discussed above, the optical field creates the symmetric superposition \((\ket{\text{bb}}+\ket{\text{tt}})/\sqrt{2}\). At \(S=0\), this state coincides with \(\ket{+}\), so the upper branch is optically bright, whereas \(\ket{-}\) has no overlap with it and is dark. In the \(\{\ket{+},\ket{-}\}\) basis, the strain-induced splitting \(S\) enters as an off-diagonal term,
\begin{equation}
    \mathcal{H}_{\text{eff}}
    =
    \mqty(
        E_{+} & -S/2\\
        -S/2 & E_{-}
    ),
\end{equation}
which mixes the bright and dark states. As long as \(S\) is not much larger than \((E_{+}-E_{-})\), the upper branch remains predominantly \(\ket{+}\) and is much brighter than the lower branch (see the detailed view in Fig.~\ref{fig:exciton_schematic}), which explains the second feature.

We fit the four-level model, with \(\Delta_{\text{1s}}=73~\unit{\meV}\) fixed by the two-body calculation, to the experimental resonance fluorescence (RF) spectra at two spots on the sample (see Appendix~\ref{app:experimental_techniques}), as shown in Fig.~\ref{fig:exciton_spectra_4level}. The voltage \(V_{\text{E}}\) in the calculation corresponds to the displacement field in the experiment, which is given as \(D/\varepsilon_{0}\) in units of \unit{\volt\per\nano\meter} \cite{huber2026optical}, where \(\varepsilon_{0}\) is the vacuum permittivity. The measured and calculated spectra are therefore shown as functions of \(D/\varepsilon_{0}\) and \(V_{\text{E}}\), respectively. The fit yields \((S,t_{\text{e}},t_{\text{h}})=(2,6,9.5)~\unit{\meV}\) and \((4,4,9)~\unit{\meV}\) for the two spots, and reproduces both the dispersions and the different oscillator strengths of the two branches.

\section{Exciton bands}
\label{sec:bands}

\begin{figure}
    \centering
    \includegraphics[width=1\linewidth]{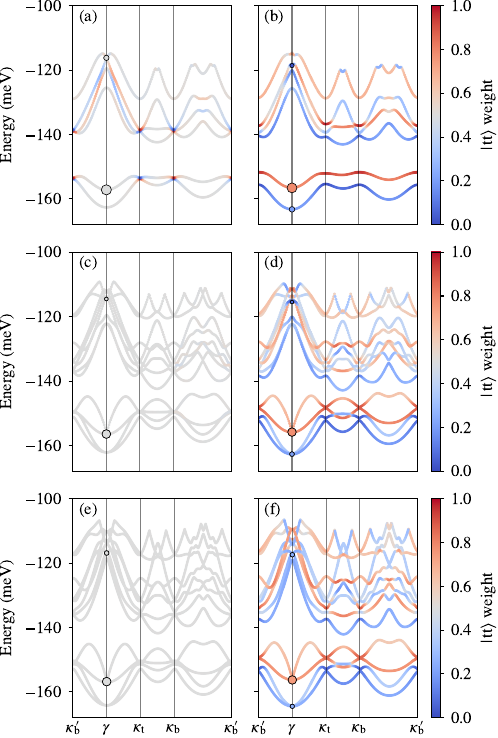}
    \caption{Exciton band structures at \(S=0\) (left column) and \(S=4~\unit{\meV}\) (right column). (a,b) Two-body calculation in the \(+\vb{K}\) valley without the exchange interaction; (c,d) two-body calculation and (e,f) two-state exciton continuum model, both including the exchange interaction. Colors indicate the \(\ket{\text{tt}}\) weight, summed over both valleys in (c)--(f); for the two-body calculation, it is normalized to the total intralayer weight, \(w_{\text{tt}}/(w_{\text{bb}}+w_{\text{tt}})\), which coincides with the absolute weight in the two-state model. The dot area at the \(\boldsymbol{\gamma}\) point scales as the square root of the oscillator strength of the state; only states with an oscillator strength above \(0.5\%\) of the total 1s oscillator strength are marked.}
    \label{fig:exciton_bands_2state_exchange}
\end{figure}

The exciton spectra discussed above are determined only by optically bright exciton states with nearly zero COM momentum, corresponding to the light-cone region of the MBZ. The same two-body calculation can be extended beyond the light-cone region to obtain the exciton band structure over the entire MBZ. We first discuss the bands without the electron--hole exchange interaction in a single valley, and then include the intravalley and intervalley exchange interaction (see Appendix~\ref{app:exciton_exchange}).

The exciton band structures obtained from the two-body calculation at \(S=0\) and \(S=4~\unit{\meV}\), in the absence of the electron--hole exchange interaction, are shown in Figs.~\hyperref[fig:exciton_bands_2state_exchange]{\ref*{fig:exciton_bands_2state_exchange}(a)} and \hyperref[fig:exciton_bands_2state_exchange]{\ref*{fig:exciton_bands_2state_exchange}(b)}, respectively. Since the interlayer 1s exciton lies about \(70~\unit{\meV}\) higher in energy than the intralayer 1s exciton, the bands shown are predominantly composed of intralayer 1s exciton states. The color indicates the relative \(\ket{\text{tt}}\) weight, with red and blue corresponding to predominantly \(\ket{\text{tt}}\) and \(\ket{\text{bb}}\), respectively. Gray regions along the bands indicate strong hybridization between \(\ket{\text{bb}}\) and \(\ket{\text{tt}}\), with neither state dominating. This hybridization arises from second-order tunneling through the interlayer exciton states \(\ket{\text{bt}}\) and \(\ket{\text{tb}}\), as described in Sec.~\ref{sec:spectra}.

The two lowest bands are separated from the higher bands by a gap of about \(10~\unit{\meV}\). They originate from the lowest COM states of the intralayer 1s excitons in the two layers, whereas the higher bands originate from higher COM states, admixed with excited states of the electron--hole relative motion. The lowest bands have a relatively narrow bandwidth, as the moiré potential flattens the COM dispersion. In these bands, \(\ket{\text{bb}}\) and \(\ket{\text{tt}}\) are strongly hybridized, except at \(\boldsymbol{\kappa}_{\text{b}}\) and \(\boldsymbol{\kappa}_{\text{t}}\), where the lowest \(\ket{\text{bb}}\) and \(\ket{\text{tt}}\) states belong to different \(C_{3}\) symmetry sectors, which suppresses their hybridization.

A sufficiently large strain-induced splitting between \(\ket{\text{bb}}\) and \(\ket{\text{tt}}\) strongly suppresses their hybridization throughout the MBZ. At \(S=4~\unit{\meV}\), the two lowest bands are therefore predominantly layer polarized [Fig.~\hyperref[fig:exciton_bands_2state_exchange]{\ref*{fig:exciton_bands_2state_exchange}(b)}], with a larger gap between them than at \(S=0\) [Fig.~\hyperref[fig:exciton_bands_2state_exchange]{\ref*{fig:exciton_bands_2state_exchange}(a)}].

The electron--hole exchange interaction couples the two valleys, so that each valley-degenerate band splits into two branches, as shown in Figs.~\hyperref[fig:exciton_bands_2state_exchange]{\ref*{fig:exciton_bands_2state_exchange}(c)} and \hyperref[fig:exciton_bands_2state_exchange]{\ref*{fig:exciton_bands_2state_exchange}(d)}. Since the exchange term acts on the bright component of the exciton states, it barely splits the lowest-energy exciton bands near \(\boldsymbol{\gamma}\), which are predominantly dark at both \(S=0\) and \(S=4~\unit{\meV}\). In contrast, the higher-energy bright exciton band splits near \(\boldsymbol{\gamma}\) into a parabolic lower branch and a linear upper branch \cite{yu2014dirac,wu2015exciton,qiu2015nonanalyticity}. At \(S=0\), the bands in the two valleys have opposite layer character due to \(C_{2y}\) symmetry \cite{wu2019topological}, so that the \(\ket{\text{tt}}\) weight summed over both valleys is nearly \(0.5\), whereas the lowest bands remain predominantly layer polarized at \(S=4~\unit{\meV}\).

Since the binding energy of the intralayer 1s exciton is much larger than the characteristic energy scale of the moiré potential, its internal motion is only weakly modified by the moiré potential. This motivates an effective exciton continuum description that retains only the COM motion of the intralayer 1s excitons, without treating their internal motion explicitly. In this description, the excitons in the two layers are subject to moiré potentials and are coupled by interlayer tunneling, analogous to a single electron or hole in a bilayer moiré system. The effective moiré-potential and interlayer-tunneling parameters are obtained from the two-body calculation, incorporating the effects of the internal structure and coupling to higher-energy exciton states.

In the \(+\vb{K}\) valley, the Hamiltonian of the two-state exciton continuum model in the basis of the intralayer 1s excitons \(\{\ket{\text{bb}},\ket{\text{tt}}\}\) reads
\begin{equation}
    \mathcal{H}_{+}^{(\text{X})}=\mqty(\frac{\hbar^{2}\vb{k}^{2}}{2M}+V_{\text{b}}^{(\text{X})}(\vb{R})-\frac{S}{2} & T^{(\text{X})}(\vb{R}) \\ T^{(\text{X})\dagger}(\vb{R}) & \frac{\hbar^{2}\vb{k}^{2}}{2M}+V_{\text{t}}^{(\text{X})}(\vb{R})+\frac{S}{2}),
    \label{eq:H_2state}
\end{equation}
where \(M\) is the exciton mass, \(V_{\text{b}}^{(\text{X})}(\vb{R})\) (\(V_{\text{t}}^{(\text{X})}(\vb{R})\)) is the intralayer moiré potential in the bottom (top) layer, and \(T^{(\text{X})}(\vb{R})\) describes the interlayer tunneling. Their symmetry-allowed forms are given in Appendix~\ref{app:continuum_models}. Here, we retain only the first-harmonic moiré potential and the constant interlayer tunneling,
\begin{align}
    V_{L}^{(\text{X})}(\vb{R})
    &=2V_{1}^{(\text{X})}\sum_{j=1,2,3}\cos(\vb{g}_{j}\vdot\vb{R}+s_{L}\psi^{(\text{X})}),
    \label{eq:V_2state} \\
    T^{(\text{X})}(\vb{R})
    &=w_{0}^{(\text{X})},
    \label{eq:T_2state}
\end{align}
where \(L=\text{b},\text{t}\) labels the bottom and top layers, with \(s_{\text{b}}=+1\) and \(s_{\text{t}}=-1\); \(\vb{g}_{1}=\frac{4\pi}{\sqrt{3}a_{\text{M}}}(1,0)^{T}\), \(\vb{g}_{j}=C_{3}^{j-1}\vb{g}_{1}\), where \(C_{3}^{j-1}\) denotes the counterclockwise rotation by angle \((j-1)2\pi/3\); and \(a_{\text{M}}=\frac{a_{0}}{2\sin(\theta/2)}\) is the moiré lattice constant, with \((a_{0},\,\theta)=(3.52~\unit{\angstrom},\,3.5\unit{\degree})\).

The Hamiltonian of this model in the \(-\vb{K}\) valley follows from time-reversal symmetry, \(\mathcal{H}_{-}^{(\text{X})}(\vb{k})=[\mathcal{H}_{+}^{(\text{X})}(-\vb{k})]^{*}\). The two valleys are coupled by the electron--hole exchange interaction, so the full two-state model reads
\begin{equation}
    \mathcal{H}^{(\text{X})}=\mathcal{H}_{+}^{(\text{X})}\oplus\mathcal{H}_{-}^{(\text{X})}+\mathcal{X}^{(\text{X})}.
    \label{eq:H_2state_full}
\end{equation}
For intralayer exciton states with COM momentum \(\vb{P}\), the effective matrix elements of the exchange term \(\mathcal{X}^{(\text{X})}\) in the valley basis \(\{\ket{+\vb{K}},\ket{-\vb{K}}\}\) are \cite{yu2014dirac,wu2015exciton,qiu2015nonanalyticity}
\begin{equation}
    \mathcal{X}_{L_{1}L_{2}}^{(\text{X})}(\vb{P})=J_{0}\vb{P}^{2}V_{L_{1}L_{2}}(\vb{P})\mqty(1 & e^{-i2\theta_{\vb{P}}} \\ e^{i2\theta_{\vb{P}}} & 1),
    \label{eq:H_continuum_exchange}
\end{equation}
where the diagonal and off-diagonal elements describe the intravalley and intervalley exchange interaction, respectively; \(L_{1}\) and \(L_{2}\) are the layer indices of the intralayer exciton states coupled by the exchange interaction; \(V_{L_{1}L_{2}}(\vb{P})\) is the intralayer (\(L_{1}=L_{2}\)) or interlayer (\(L_{1}\neq L_{2}\)) Coulomb interaction in momentum space; \(\theta_{\vb{P}}\) is the polar angle of \(\vb{P}\), defined by \(\vb{P}=\abs{\vb{P}}(\cos\theta_{\vb{P}},\sin\theta_{\vb{P}})\); and \(J_{0}\approx 0.00942\) is a dimensionless coefficient describing the strength of the exchange interaction, obtained from the underlying two-band \(\vb{k}\vdot\vb{p}\) Hamiltonian (see Appendix~\ref{app:continuum_exchange}).

The effective parameters are obtained from the single-valley two-body Hamiltonian \(\mathcal{H}_{+}\) without the electron--hole exchange interaction [Eq.~\eqref{eq:H_single_valley}], using Löwdin partitioning \cite{lowdin1951note,lowdin1962studies}, which incorporates contributions from the exciton states outside the two-state subspace (see Appendix~\ref{app:effective_parameters}). The resulting effective Hamiltonian reads
\begin{equation}
    \mathcal{H}_{\text{eff}}(\omega)=\mathcal{H}_{\text{rr}}+\mathcal{H}_{\text{rx}}\qty(\omega I-\mathcal{H}_{\text{xx}})^{-1}\mathcal{H}_{\text{xr}},
    \label{eq:H_eff_partition}
\end{equation}
where the subscript r denotes the retained subspace of the bare intralayer 1s states \(\ket{\text{bb}}\) and \(\ket{\text{tt}}\), and x denotes the excluded subspace of all other basis states, such as the interlayer excitons and excited relative-motion states. \(\mathcal{H}_{\text{eff}}\) is evaluated at the bare intralayer 1s energy \(\omega=E_{\text{1s}}^{(\text{intra})}\). The moiré potential and interlayer tunneling are then read off from the matrix elements of \(\mathcal{H}_{\text{eff}}\). The resulting parameters are listed in Table~\ref{tab:params_2state_first_harmonic}; the neglected terms barely modify the bands (see Appendix~\ref{app:continuum_models}). The corresponding band structures at \(S=0\) and \(S=4~\unit{\meV}\) are shown in Figs.~\hyperref[fig:exciton_bands_2state_exchange]{\ref*{fig:exciton_bands_2state_exchange}(e)} and \hyperref[fig:exciton_bands_2state_exchange]{\ref*{fig:exciton_bands_2state_exchange}(f)}, respectively.

The two-state exciton continuum model reproduces the two-body calculation for the four lowest exciton bands. Specifically, their energy dispersion and degree of layer hybridization across the MBZ, as well as the oscillator strength at the \(\boldsymbol{\gamma}\) point, are well captured at both \(S=0\) and \(S=4~\unit{\meV}\). For the higher bands shown, the overall energy dispersion and layer hybridization are also qualitatively reproduced.

\section{Polaron spectra}
\label{sec:polaron}

When the system is doped, an optically injected exciton interacts with the surrounding carriers and forms an exciton-polaron \cite{sidler2017fermi,efimkin2017many}. We describe the exciton-polaron as an exciton dressed by particle--hole excitations of a non-interacting carrier background. In such a process, exciton--carrier scattering promotes a carrier from an occupied state to a higher-energy unoccupied state and changes the exciton momentum and energy. This description is most justified for incompressible states at integer fillings, where a gap separates the occupied and unoccupied carrier bands. In this regime, apart from the valley polarization of the carriers, carrier--carrier interactions mainly renormalize the gap without qualitatively changing the low-energy excitations, which are dominated by particle--hole excitations across the gap. Beyond this regime, we will show that our description still qualitatively captures the main features of the spectra from \(\nu=0\) to \(\nu=-1\).

\begin{figure}
    \centering
    \includegraphics[width=1\linewidth]{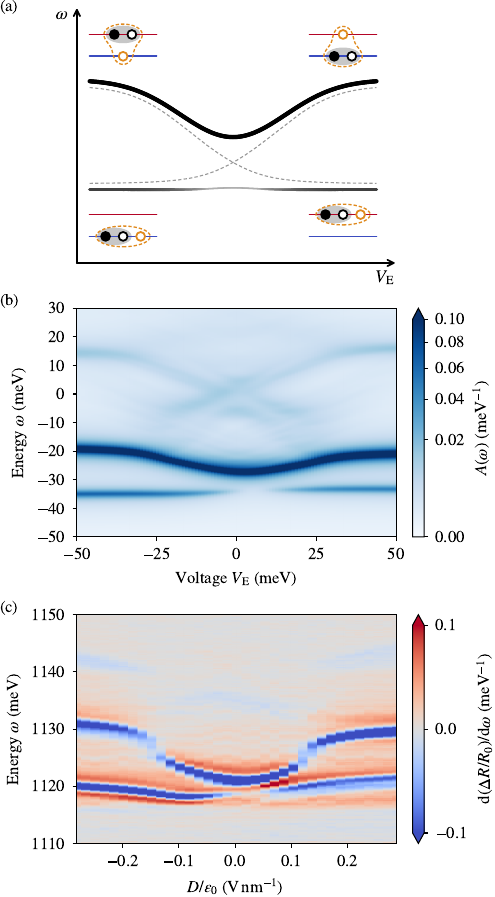}
    \caption{(a) Schematic of the two lowest polaron branches at \(\nu=-1\) and \(S=0\) as a function of the voltage \(V_{\text{E}}\) (solid lines), where the thickness of the lines indicates the oscillator strength. The dashed lines show the two polaron levels without hybridization, which cross at \(V_{\text{E}}=0\). The drawings show the layer configurations at large \(\abs{V_{\text{E}}}\), where the doped holes (orange open circles) are polarized in the bottom (top) layer for \(V_{\text{E}}<0\) (\(V_{\text{E}}>0\)): in the lower (upper) branch, the exciton is in the same (opposite) layer as the doped holes. The dashed outline marks the exciton dressed by the doped holes through their attractive interaction, and the other symbols are as in Fig.~\ref{fig:overview_schematic}. (b) Calculated polaron spectra \(A(\omega)\) at \(\nu=-1\) and \(S=2~\unit{\meV}\) as a function of \(V_{\text{E}}\). (c) Experimental differentiated reflectance contrast spectra \(\dd(\Delta R/R_{0})/\dd{\omega}\) at \(\nu\approx -1\) as a function of the displacement field \(D/\varepsilon_{0}\).}
    \label{fig:polaron_spectra_voltage_S2}
\end{figure}

In the presence of an out-of-plane magnetic field, the doped holes are polarized into a single valley. The energy of an exciton in the opposite valley is lowered by its attractive interaction with the holes, whereas an exciton in the same valley is shifted to higher energy due to phase-space filling \cite{smolenski2019interaction}. Since these mean-field shifts dominate at \(\nu=-1\), the splitting between the polaron resonances of the two valleys directly reflects the difference between these two contributions. In the valley-resolved reflectance spectra at \(\nu\approx -1\), the dominant resonance of the same-valley exciton [Fig.~\hyperref[fig:polaron_spectra_voltage_reflectance_rf]{\ref*{fig:polaron_spectra_voltage_reflectance_rf}(a)}] lies about \(20~\unit{\meV}\) above that of the opposite-valley exciton [Fig.~\hyperref[fig:polaron_spectra_voltage_S2]{\ref*{fig:polaron_spectra_voltage_S2}(c)}] near \(D=0\). The two valleys are thus strongly detuned in energy, which suppresses their coupling by the intervalley exchange interaction. We therefore neglect this coupling and only consider the exciton in the valley opposite to the holes.

The Hamiltonian describing an exciton interacting with the doped carrier background is
\begin{equation}
    \mathcal{H}_{\text{polaron}}=\mathcal{H}_{\text{e}}+\mathcal{H}_{\text{X}}+\mathcal{H}_{\text{e--X}},
    \label{eq:H_total}
\end{equation}
where \(\mathcal{H}_{\text{e}}=\sum_{\vb{k}n}\varepsilon_{\vb{k}n}^{(\text{e})}e_{\vb{k}n}^{\dagger}e_{\vb{k}n}\) and \(\mathcal{H}_{\text{X}}=\sum_{\vb{q}\gamma}\varepsilon_{\vb{q}\gamma}^{(\text{X})}X_{\vb{q}\gamma}^{\dagger}X_{\vb{q}\gamma}\) are the single-particle Hamiltonians of the doped carriers and excitons, respectively, with \(e_{\vb{k}n}^{\dagger}\) (\(e_{\vb{k}n}\)) creating (annihilating) a carrier with quasi-momentum \(\vb{k}\) and band index \(n\), and \(X_{\vb{q}\gamma}^{\dagger}\) (\(X_{\vb{q}\gamma}\)) creating (annihilating) an exciton with quasi-momentum \(\vb{q}\) and band index \(\gamma\); and \(\mathcal{H}_{\text{e--X}}=\frac{1}{\mathcal{A}}\sum_{\tilde{\vb{k}},\tilde{\vb{p}},\tilde{\vb{q}}}V_{\tilde{\vb{k}}-\tilde{\vb{p}}}X_{\tilde{\vb{q}}-\tilde{\vb{k}}+\tilde{\vb{p}}}^{\dagger}e_{\tilde{\vb{k}}}^{\dagger}e_{\tilde{\vb{p}}}X_{\tilde{\vb{q}}}\) is the exciton--carrier interaction Hamiltonian, with \(\mathcal{A}\) the system area. Here, momenta with a tilde are total momenta, whereas those without a tilde are quasi-momenta defined in the MBZ. The carrier bands are obtained from the single-particle valence-band Hamiltonian in Eq.~\eqref{eq:H_h} for the occupied valley, with the parameters in Table~\ref{tab:params_e_h}. The exciton bands are obtained from the two-state continuum model in Eq.~\eqref{eq:H_2state} for the opposite valley, with the parameters in Table~\ref{tab:params_2state_first_harmonic}, including the intravalley exchange interaction.

\begin{figure}
    \centering
    \includegraphics[width=1\linewidth]{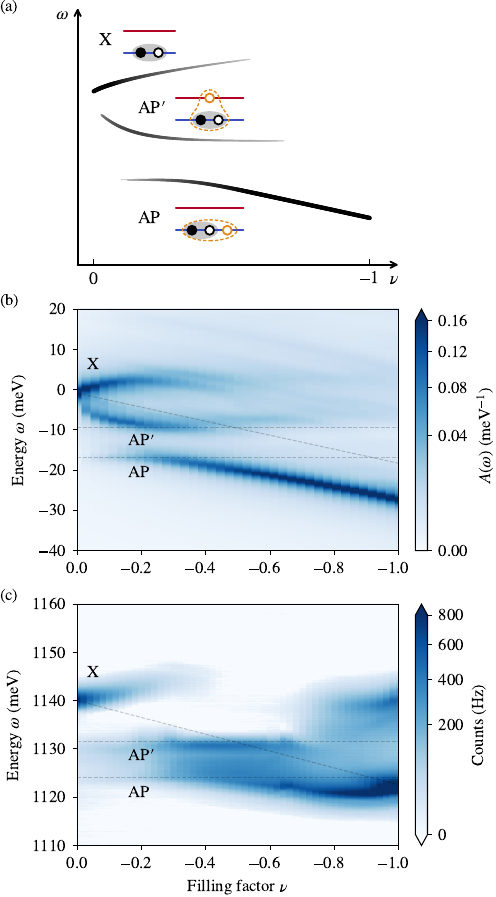}
    \caption{(a) Schematic of the exciton and attractive-polaron resonances at \(V_{\text{E}}=0\) as a function of the filling factor \(\nu\), with the layer configurations drawn as in Fig.~\hyperref[fig:polaron_spectra_voltage_S2]{\ref*{fig:polaron_spectra_voltage_S2}(a)}. (b) Calculated polaron spectra \(A(\omega)\) at \(V_{\text{E}}=0\) and \(S=0\) as a function of \(\nu\). (c) Experimental RF spectra at \(D=0\) as a function of \(\nu\). X denotes the exciton branch, and AP and AP\('\) denote the attractive polarons arising from the attractive interaction between the exciton and the holes in the same and opposite layers, respectively. The sloped dashed line marks the energy of the Hartree-shifted exciton [Fig.~\hyperref[fig:polaron_spectra_0ph]{\ref*{fig:polaron_spectra_0ph}(b)}], and the horizontal dashed lines mark the energies of AP and AP\('\) at their flattest parts, which indicate the two trion levels coupled to the Hartree-shifted exciton. In (c), the same lines are rigidly shifted such that the sloped line starts at the experimental exciton peak at \(\nu=0\).}
    \label{fig:polaron_spectra_filling}
\end{figure}

For the exciton--carrier interaction, we use a Gaussian potential with a short interaction range \(r_{\text{I}}=15~\unit{\angstrom}\), \(V^{(LL')}(\vb{r})=-V_{0}^{(LL')}\exp(-r^{2}/r_{\text{I}}^{2})\), where \(L\) and \(L'\) are the layers of the intralayer exciton and the carrier, respectively. A short-range form is appropriate since the long-range Coulomb interactions of the electron and hole in the exciton with a carrier largely cancel \cite{fey2020theory}. The amplitude depends only on whether the exciton and carrier are in the same layer or in opposite layers. We use \(V_{0}^{(\text{intra})}=80~\unit{\meV}\) and \(V_{0}^{(\text{inter})}=60~\unit{\meV}\) such that the energies of the two attractive-polaron resonances, arising from the attraction between the exciton and holes in the same and the opposite layer, agree with the experimental spectra at their flattest parts (horizontal dashed lines in Fig.~\ref{fig:polaron_spectra_filling}).

Following the description above, we solve the Hamiltonian in Eq.~\eqref{eq:H_total} using the Chevy variational ansatz \cite{chevy2006universal,amelio2024polaron}. The ansatz truncates the Hilbert space to the bare-exciton states and the states containing a single particle--hole (1-ph) excitation of the carrier background, and has been remarkably successful in capturing the optical spectra of doped monolayer TMDs \cite{sidler2017fermi}. For an initial exciton state with quasi-momentum \(\vb{q}\), the variational wave function takes the form
\begin{equation}
    \begin{aligned}
        \ket{\Psi_{\vb{q}}}
        &=\biggl(\sum_{\gamma}\psi_{\gamma}X_{\vb{q}\gamma}^{\dagger} \\
        &~~~~+\sum_{\vb{k}\alpha,\vb{p}\beta,\gamma}\psi_{\gamma}^{\vb{k}\alpha,\vb{p}\beta}X_{\vb{q}-\vb{k}+\vb{p},\gamma}^{\dagger}e_{\vb{k}\alpha}^{\dagger}e_{\vb{p}\beta}\biggr)\ket{\mathcal{F}},
    \end{aligned}
    \label{eq:variational_wave_function}
\end{equation}
where \(\ket{\mathcal{F}}=\prod_{\vb{p}_{0}\beta_{0}}e_{\vb{p}_{0}\beta_{0}}^{\dagger}\ket{0}\) denotes the initial state of the doped carriers in the absence of the exciton, and \(\psi_{\gamma}\) and \(\psi_{\gamma}^{\vb{k}\alpha,\vb{p}\beta}\) are variational coefficients. The first term represents the bare-exciton sector, in which the carrier background remains in its initial state \(\ket{\mathcal{F}}\). The second term represents the 1-ph sector, in which a carrier is promoted from an occupied state \((\vb{p},\beta)\) to an unoccupied state \((\vb{k},\alpha)\), while the exciton momentum changes from \(\vb{q}\) to \(\vb{q}-\vb{k}+\vb{p}\), conserving the total quasi-momentum.

Projecting the Schrödinger equation \(\mathcal{H}_{\text{polaron}}\ket{\Psi_{\vb{q}}}=E\ket{\Psi_{\vb{q}}}\) onto the variational subspace given by Eq.~\eqref{eq:variational_wave_function}, we obtain a set of coupled equations for the variational coefficients, whose explicit forms are presented in Appendix~\ref{app:polaron}. There are three types of terms arising from the exciton--carrier interaction: a mean-field (Hartree) term describing the carrier-induced potential on the exciton, particle--hole creation and annihilation terms coupling the bare-exciton and 1-ph sectors, and scattering terms within the 1-ph sector \cite{amelio2024polaron}. These coupled equations determine the polaron eigenenergies and eigenstates.

We calculate the polaron spectra from the spectral function in Eq.~\eqref{eq:A_exciton}, with \(E_{n}\) and \(\ket{n}\) now the variational eigenenergies and eigenstates of \(\mathcal{H}_{\text{polaron}}\). The oscillator strength of the eigenstate \(\ket{n}\) is then \(\lvert\bra{n}X_{\text{opt}}^{\dagger}\ket{\mathcal{F}}\rvert^{2}\), with \(\ket{\mathcal{F}}\) in place of \(\ket{0}\).

The calculated polaron spectra at \(\nu=-1\) and \(S=2~\unit{\meV}\) as a function of the voltage \(V_{\text{E}}\) are shown in Fig.~\hyperref[fig:polaron_spectra_voltage_S2]{\ref*{fig:polaron_spectra_voltage_S2}(b)}, together with the experimental reflectance spectra at \(\nu\approx -1\) in Fig.~\hyperref[fig:polaron_spectra_voltage_S2]{\ref*{fig:polaron_spectra_voltage_S2}(c)}. This value of \(S\) is chosen to reproduce the asymmetry of the measured spectra with respect to \(D=0\). In the calculation, the polaron energy \(\omega\) is measured from the bright 1s exciton in the absence of doping. The experimental reflectance spectra are detected in \(\sigma^{-}\) polarization, which probes excitons in the valley opposite to that of the holes. The reflectance spectra detected in \(\sigma^{+}\) polarization, which probe excitons in the same valley as the holes, and the cross-linearly polarized RF spectra, which probe excitons in both valleys, are shown in Figs.~\hyperref[fig:polaron_spectra_voltage_reflectance_rf]{\ref*{fig:polaron_spectra_voltage_reflectance_rf}(a)} and \hyperref[fig:polaron_spectra_voltage_reflectance_rf]{\ref*{fig:polaron_spectra_voltage_reflectance_rf}(b)} in Appendix~\ref{app:polaron}, respectively. In both reflectance spectra, the reflectance contrast is differentiated with respect to energy to remove the background reflection from the detected signal.

The two lowest branches in Fig.~\hyperref[fig:polaron_spectra_voltage_S2]{\ref*{fig:polaron_spectra_voltage_S2}(b)} originate primarily from the intralayer excitons in the two layers, shifted by the Hartree potential of the doped holes, as sketched in Fig.~\hyperref[fig:polaron_spectra_voltage_S2]{\ref*{fig:polaron_spectra_voltage_S2}(a)}. They are dominated by the bare-exciton sector of the variational wave function, corresponding to the first term in Eq.~\eqref{eq:variational_wave_function}. Since the intralayer exciton--hole interaction is stronger than the interlayer one, an unequal hole distribution between the two layers shifts the two intralayer excitons differently. We denote this relative shift by \(\delta_{\text{H}}\) and call it the Hartree-induced splitting. At large positive \(V_{\text{E}}\), the holes are polarized in the top layer, and the upper (lower) branch is mainly associated with Hartree-shifted excitons in the bottom (top) layer, while the roles of the two layers are reversed at large negative \(V_{\text{E}}\). Around \(V_{\text{E}}\approx 0\), the holes are nearly equally distributed between the two layers, so the two Hartree-shifted excitons (dashed lines in the schematic) are close in energy and strongly hybridize, similar to the exciton spectra discussed in Sec.~\ref{sec:spectra}.

Since \(\delta_{\text{H}}\) enters the intralayer exciton energies in the same way as \(S\), these features follow from the effective two-level Hamiltonian in Sec.~\ref{sec:spectra} with \(S\) replaced by \(S+\delta_{\text{H}}\). The two splittings compensate each other at \(S+\delta_{\text{H}}=0\), where the mixing between \(\ket{+}\) and \(\ket{-}\) vanishes and the lower branch is dark. This occurs at \(V_{\text{E}}=0\) for \(S=0\), and at \(V_{\text{E}}\approx 5~\unit{\meV}\) for \(S=2~\unit{\meV}\) [Fig.~\hyperref[fig:polaron_spectra_voltage_S2]{\ref*{fig:polaron_spectra_voltage_S2}(b)}]. As \(V_{\text{E}}\) is tuned away from this point, \(\abs{S+\delta_{\text{H}}}\) increases, so that the hybridization is no longer perfect and the lower branch picks up oscillator strength. When \(\abs{S+\delta_{\text{H}}}\) is not much larger than \((E_{+}-E_{-})\), the upper branch retains more of the bright component and carries a larger oscillator strength. When \(\abs{S+\delta_{\text{H}}}\gg(E_{+}-E_{-})\), the hybridization is suppressed and each branch approaches an intralayer exciton in one of the two layers, so that their oscillator strengths become comparable.

The higher-energy resonances involve particle--hole excitations of the doped holes in addition to the exciton, and the energy of these excitations places them above the two lowest branches. They have a large contribution from the 1-ph sector of the variational wave function, corresponding to the second term in Eq.~\eqref{eq:variational_wave_function}. Among them, two weak branches form an X-shaped feature centered near \(V_{\text{E}}=0\) and \(\omega=0\) [Fig.~\hyperref[fig:polaron_spectra_voltage_S2]{\ref*{fig:polaron_spectra_voltage_S2}(b)}]. From \(V_{\text{E}}\approx -25\) to \(25~\unit{\meV}\), one of them shifts to higher energy and the other to lower energy roughly linearly with \(V_{\text{E}}\), so that they cross near \(V_{\text{E}}\approx 0\). The linear voltage dependence comes from the interlayer hole excitations involved in these branches. In such an excitation, a hole is scattered into a state with a different layer character, and the two branches correspond to hole transfer in opposite directions between the layers, so their energies shift approximately linearly with \(V_{\text{E}}\) but with opposite signs. At larger \(\abs{V_{\text{E}}}\), interlayer hole excitations become too costly, and the 1-ph resonances are dominated by intralayer hole excitations, whose energies are independent of \(V_{\text{E}}\). These weak resonances acquire oscillator strength through hybridization with the bright moiré exciton, giving rise to a plateau around \(15~\unit{\meV}\). In the absence of the 1-ph sector, this bright moiré exciton appears as a separate resonance around \(23~\unit{\meV}\) [Fig.~\hyperref[fig:polaron_spectra_0ph]{\ref*{fig:polaron_spectra_0ph}(a)}].

The calculated spectra reproduce the main features of the measured reflectance spectra in Fig.~\hyperref[fig:polaron_spectra_voltage_S2]{\ref*{fig:polaron_spectra_voltage_S2}(c)}. The two lowest branches are observed: the brighter upper one has its energy minimum near \(D=0\) and saturates at large \(\abs{D}\), while the weaker lower one depends only weakly on \(D\) and becomes dark at a small positive \(D\), as in the calculated spectra at \(S=2~\unit{\meV}\). At large \(\abs{D}\), a weak flat resonance appears above the two lowest branches, similar to the calculated plateau. However, beyond this qualitative agreement, the energy scales differ, most notably for the higher-energy resonances, which lie much closer to the two lowest branches in the experiment than in the calculation. This may be mainly due to the renormalization of the hole bands by hole--hole interactions, which are not included in our model.

To obtain a broader picture beyond integer filling, we also calculate the polaron spectra as a function of the filling factor from \(\nu=0\) to \(\nu=-1\), as shown in Fig.~\hyperref[fig:polaron_spectra_filling]{\ref*{fig:polaron_spectra_filling}(b)}. At non-integer fillings, our previous assumptions are less justified, since carrier--carrier interactions and many-body correlations become important. Nevertheless, the calculated spectra provide a useful reference for interpreting the experimental spectra. Deviations from this reference may indicate possible signatures of interaction effects beyond the approximation of non-interacting carriers.

In Fig.~\hyperref[fig:polaron_spectra_filling]{\ref*{fig:polaron_spectra_filling}(b)}, ``X'' denotes the exciton resonance, and ``AP'' and ``AP\('\)'' denote the attractive-polaron resonances originating from an exciton dressed by holes in the same and opposite layers, respectively. The sloped dashed line marks the Hartree-shifted exciton, i.e., the bare 1s exciton redshifted nearly linearly with filling due to the Hartree potential of the hole background. It follows the lower branch in the polaron spectra calculated by retaining only the bare-exciton sector of the variational wave function [Fig.~\hyperref[fig:polaron_spectra_0ph]{\ref*{fig:polaron_spectra_0ph}(b)}]. The two horizontal dashed lines are guides to the eye marking the flattest parts of AP and AP\('\), which roughly indicate the energies of the intralayer and interlayer trions, respectively.

The calculated spectra can be loosely understood as the hybridization of the Hartree-shifted exciton with the two trion levels, as sketched in Fig.~\hyperref[fig:polaron_spectra_filling]{\ref*{fig:polaron_spectra_filling}(a)}. At \(\nu=0\), the oscillator strength resides entirely in X. As the filling increases, the Hartree-shifted exciton redshifts and first hybridizes with the upper level, giving rise to AP\('\) and transferring oscillator strength to it. Increasing the filling further brings the Hartree-shifted exciton close to the lower level, and their hybridization gives rise to AP and transfers oscillator strength to it. In this regime, from \(\nu\approx -0.3\) to \(-1\), AP\('\) shifts only weakly with filling and gradually loses oscillator strength as the Hartree-shifted exciton moves away from it. At the same time, AP gains an increasing weight of the Hartree-shifted exciton and becomes the brightest resonance, while it continues to redshift with increasing filling. However, AP remains about \(10~\unit{\meV}\) below the Hartree-shifted exciton, since its partial trion character lowers its energy.

Our calculation reproduces the main features of the measured filling dependence shown in Fig.~\hyperref[fig:polaron_spectra_filling]{\ref*{fig:polaron_spectra_filling}(c)}. As the filling increases, X blueshifts and gradually loses its oscillator strength, while AP\('\) and AP emerge below it. AP\('\) appears about \(10~\unit{\meV}\) below X and remains nearly flat, whereas AP redshifts with increasing filling, in agreement with our calculations. However, beyond this qualitative agreement, the calculation and experiment differ quantitatively, most notably in the filling dependence of AP: the calculated AP shifts much more strongly with filling than the experimental one. We attribute this mainly to two factors. First, hole--hole interactions, which are not included in our model, drive the holes into a correlated incompressible state at \(\nu=-1\) \cite{zeng2023thermodynamic,cai2023signatures}. While the experimental AP redshifts roughly linearly from \(\nu\approx -0.5\) to \(-0.9\), it jumps above this linear trend near \(\nu=-1\). In addition, the realistic trion is a three-body bound state, whose internal structure is not captured by our effective exciton--carrier two-body interaction. The Hartree shift in our calculation depends on the form of this interaction and is therefore not expected to be quantitatively accurate.

\section{Topological excitons}
\label{sec:topology}

The exciton bands discussed in Sec.~\ref{sec:bands} show that interlayer tunneling of the electron and hole strongly hybridizes exciton states with different layer configurations, with a hybridization that varies across the MBZ. Such momentum-dependent layer hybridization is a natural source of non-trivial band topology, analogous to the Chern bands of holes in t\ce{MoTe2}. However, strain is generically present in t\ce{MoTe2} samples and splits the intralayer excitons \(\ket{\text{bb}}\) and \(\ket{\text{tt}}\), which suppresses their hybridization. In this section, we show that tuning an interlayer exciton into resonance with an intralayer exciton by applying a large voltage \(V_{\text{E}}\) in the absence of doping provides a hybridization channel that is robust against strain, rendering the lowest exciton band an isolated Chern band. We focus on the resonance between \(\ket{\text{bt}}\) and the lower intralayer exciton \(\ket{\text{bb}}\); other pairs can be treated analogously.

\begin{figure}
    \centering
    \includegraphics[width=1\linewidth]{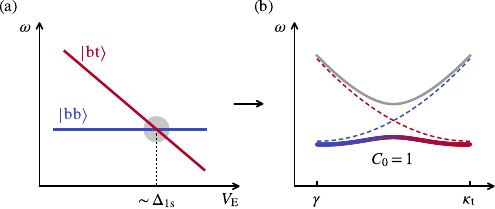}
    \caption{Schematic of the exciton hybridization underlying topological exciton bands. (a) The intralayer exciton \(\ket{\text{bb}}\) is insensitive to the voltage \(V_{\text{E}}\), whereas the energy of the interlayer exciton \(\ket{\text{bt}}\) decreases linearly with \(V_{\text{E}}\). The gray disk highlights the resonance between \(\ket{\text{bb}}\) and \(\ket{\text{bt}}\) at \(V_{\text{E}}\sim\Delta_{\text{1s}}\), where hole tunneling hybridizes the two states. (b) Exciton bands at the resonance between \(\boldsymbol{\gamma}\) and \(\boldsymbol{\kappa}_{\text{t}}\). The dashed lines show the bands of \(\ket{\text{bb}}\) (blue) and \(\ket{\text{bt}}\) (red) without hole tunneling, and the solid lines show the hybridized bands. The color of the lowest band indicates its layer character, which changes from \(\ket{\text{bb}}\) at \(\boldsymbol{\gamma}\) to \(\ket{\text{bt}}\) at \(\boldsymbol{\kappa}_{\text{t}}\), and its Chern number is \(C_{0}=1\).}
    \label{fig:topological_schematic}
\end{figure}

The underlying mechanism is illustrated in Fig.~\ref{fig:topological_schematic}, with the energies of all four layer configurations shown in Fig.~\ref{fig:exciton_schematic}. The strain-induced splitting \(S\) lowers \(\ket{\text{bb}}\) with respect to \(\ket{\text{tt}}\). Since the electron and hole of these intralayer excitons reside in the same layer, their energies are insensitive to \(V_{\text{E}}\), while the interlayer excitons \(\ket{\text{bt}}\) and \(\ket{\text{tb}}\), with opposite out-of-plane dipoles, shift linearly with \(V_{\text{E}}\) in opposite directions. At sufficiently large positive \(V_{\text{E}}\), \(\ket{\text{bt}}\) approaches \(\ket{\text{bb}}\) [Fig.~\hyperref[fig:topological_schematic]{\ref*{fig:topological_schematic}(a)}], and the two exciton bands are hybridized by tunneling of the hole from the bottom to the top layer, while the electron remains in the bottom layer. Since \(\ket{\text{tt}}\) and \(\ket{\text{tb}}\) are detuned from this resonance by \(S\) and \(2V_{\text{E}}\), respectively, the low-energy physics is primarily governed by the two exciton states \(\ket{\text{bb}}\) and \(\ket{\text{bt}}\), with a smaller admixture of \(\ket{\text{tt}}\). The layer character of the low-energy bands varies with momentum across the MBZ [Fig.~\hyperref[fig:topological_schematic]{\ref*{fig:topological_schematic}(b)}], which is the origin of the non-trivial band topology discussed below.

\begin{figure}
    \centering
    \includegraphics[width=1\linewidth]{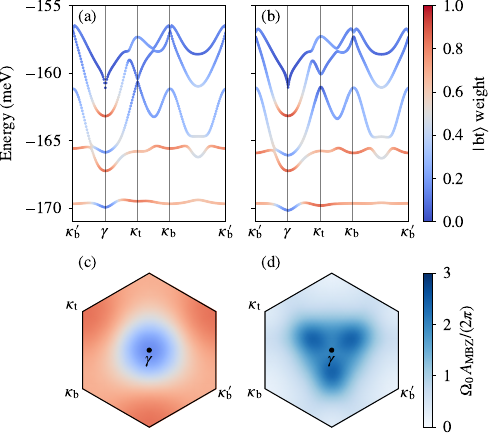}
    \caption{Comparison of the five lowest exciton bands from (a) the two-body calculation at \(V_{\text{E}}=60~\unit{\meV}\) and (b) the four-state continuum model at \(V_{\text{E}}=66~\unit{\meV}\), with parameters obtained by projection onto the bare 1s exciton states and with an overall energy shift. (c) \(\ket{\text{bt}}\) weight and (d) Berry curvature \(\Omega_{0}\) of the lowest band over the MBZ. The Berry curvature is given in units of \(2\pi/A_{\text{MBZ}}\), with \(A_{\text{MBZ}}\) the area of the MBZ, so that its average equals the Chern number \(C_{0}=1\). All calculations use a twist angle \(\theta=3.0\unit{\degree}\), a strain-induced splitting \(S=4~\unit{\meV}\), and a valley splitting \(\Delta_{\text{Z}}=4~\unit{\meV}\). Colors in (a)--(c) indicate the \(\ket{\text{bt}}\) weight summed over both valleys.}
    \label{fig:topological_bands}
\end{figure}

\begin{figure}
    \centering
    \includegraphics[width=1\linewidth]{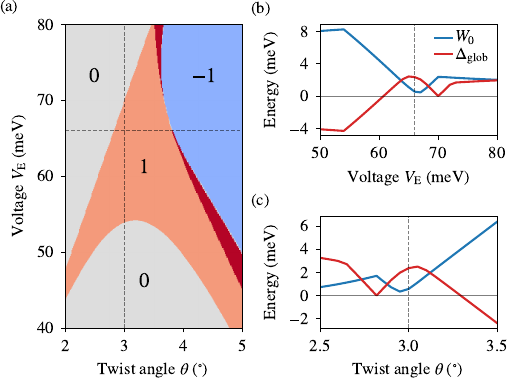}
    \caption{Topological phase diagram of the lowest exciton band in the four-state continuum model, with parameters obtained by projection onto the bare 1s exciton states. (a) Chern number \(C_{0}\) as a function of the twist angle \(\theta\) and the voltage \(V_{\text{E}}\). (b) Bandwidth \(W_{0}\) and global gap \(\Delta_{\text{glob}}\) at \(\theta=3.0\unit{\degree}\) as functions of \(V_{\text{E}}\), and (c) the same quantities at \(V_{\text{E}}=66~\unit{\meV}\) as functions of \(\theta\). Dashed lines in (a) indicate these cuts. All calculations use a strain-induced splitting \(S=4~\unit{\meV}\) and a valley splitting \(\Delta_{\text{Z}}=4~\unit{\meV}\).}
    \label{fig:topological_phase}
\end{figure}

To describe the topology, we use a four-state exciton continuum model in the basis \(\{\ket{\text{bb}},\ket{\text{bt}},\ket{\text{tb}},\ket{\text{tt}}\}\) in both valleys, including the electron--hole exchange interaction. It extends the two-state model in Eq.~\eqref{eq:H_2state} by retaining the interlayer excitons, which can no longer be eliminated near the resonance. The parameters of this model are obtained by projecting the moiré potentials and interlayer tunneling onto the bare 1s exciton states. They depend only on the twist angle \(\theta\) and can be evaluated efficiently, whereas \(V_{\text{E}}\) only shifts the energies of the interlayer excitons. This allows us to study the topology as a function of the twist angle \(\theta\) and the voltage \(V_{\text{E}}\). For this, we use a single set of continuum-model parameters for the electron and hole (Table~\ref{tab:params_e_h}) \cite{mao2024transfer}, so that \(\theta\) enters only through the moiré lattice constant \(a_{\text{M}}\), which changes the effective moiré potentials and interlayer tunneling of the excitons. The details are given in Appendices~\ref{app:continuum_models} and \ref{app:continuum_exchange}.

Time-reversal symmetry relates the two valleys and would have resulted in valley-contrasting Chern numbers if the electron--hole exchange interaction had been negligible. However, since the exchange interaction couples the two valleys for bright excitons, the valley is no longer conserved, and the valley-coupled exciton bands carry zero total Chern number in the absence of an external magnetic field. We therefore include a valley splitting \(\Delta_{\text{Z}}\) between excitons in the \(+\vb{K}\) and \(-\vb{K}\) valleys, induced by an out-of-plane magnetic field \(B\) through the valley Zeeman effect, \(\Delta_{\text{Z}}=\abs{g}\mu_{\text{B}}B\). We use \(\Delta_{\text{Z}}=4~\unit{\meV}\), which corresponds to \(B\approx 15~\unit{\tesla}\) for the exciton \(g\)-factor \(\abs{g}\approx 4.7\) of monolayer \ce{MoTe2} \cite{arora2016valley}.

The Chern number \(C_{0}\) of the lowest band is computed from the Berry flux through the plaquettes of a discretized MBZ \cite{fukui2005chern}. We further characterize the lowest band by its bandwidth \(W_{0}\) and the global gap \(\Delta_{\text{glob}}\), defined as the difference between the minimum of the second band and the maximum of the lowest band.

We first consider a representative point at \(\theta=3.0\unit{\degree}\), \(S=4~\unit{\meV}\), and \(V_{\text{E}}=66~\unit{\meV}\), close to the \(\ket{\text{bb}}\)--\(\ket{\text{bt}}\) resonance, and verify the continuum model against the full two-body calculation in Figs.~\hyperref[fig:topological_bands]{\ref*{fig:topological_bands}(a)} and \hyperref[fig:topological_bands]{\ref*{fig:topological_bands}(b)}. The continuum model reproduces the dispersion and the \(\ket{\text{bt}}\) weight of the low-energy bands. The projection onto the bare 1s states yields moiré potentials and interlayer tunneling close to those obtained by Löwdin partitioning, but neglects the diagonal energy shifts \(\delta E_{LL'}^{(\text{X})}\) arising from level repulsion by excited states of the electron--hole relative motion (see Appendix~\ref{app:effective_parameters}). The downward shift is larger for the interlayer 1s excitons than for the intralayer 1s excitons, which reduces their energy separation. Since these shifts are momentum independent, they only change the detuning between the intralayer and interlayer excitons: the \(\ket{\text{bb}}\)--\(\ket{\text{bt}}\) resonance in the continuum model occurs at a voltage about \(6~\unit{\meV}\) higher than in the two-body calculation, while the band structure at the shifted voltage agrees up to an overall energy shift.

The \(\ket{\text{bt}}\) weight and the Berry curvature of the lowest band over the MBZ are shown in Figs.~\hyperref[fig:topological_bands]{\ref*{fig:topological_bands}(c)} and \hyperref[fig:topological_bands]{\ref*{fig:topological_bands}(d)}, respectively. Since the twist separates the valley centers of the two layers in momentum space, the kinetic energy of \(\ket{\text{bb}}\) is minimal at \(\boldsymbol{\gamma}\), whereas that of \(\ket{\text{bt}}\) is minimal at \(\boldsymbol{\kappa}_{\text{t}}\). The lowest band is therefore predominantly intralayer near \(\boldsymbol{\gamma}\) and predominantly interlayer near \(\boldsymbol{\kappa}_{\text{t}}\). This momentum-dependent layer hybridization renders the lowest band topologically nontrivial, with the Chern number \(C_{0}=1\) and a Berry curvature that is smoothly distributed over the entire MBZ. Moreover, the lowest band is flat and well separated from the higher bands, with a bandwidth of \(W_{0}=0.57~\unit{\meV}\) much smaller than the global gap of \(\Delta_{\text{glob}}=2.4~\unit{\meV}\). Such a smooth Berry curvature and small bandwidth make this band a promising platform for correlated topological phases of interacting excitons.

Beyond this representative point, we map out the phase diagram at \(S=4~\unit{\meV}\) in Fig.~\ref{fig:topological_phase}. The lowest band carries \(C_{0}=1\) in a window along the \(\ket{\text{bb}}\)--\(\ket{\text{bt}}\) resonance [Fig.~\hyperref[fig:topological_phase]{\ref*{fig:topological_phase}(a)}]. This window extends from \(V_{\text{E}}\approx 54\) to \(70~\unit{\meV}\) at \(\theta=3.0\unit{\degree}\), and from \(\theta\approx 2.8\unit{\degree}\) to \(3.8\unit{\degree}\) at \(V_{\text{E}}=66~\unit{\meV}\). The boundaries of the window are marked by closings of the direct gap between the two lowest bands, at which the Chern number changes: at \(\theta=3.0\unit{\degree}\), the gap closes at \(\boldsymbol{\kappa}_{\text{t}}\) for \(V_{\text{E}}\approx 54~\unit{\meV}\) and at \(\boldsymbol{\gamma}\) for \(V_{\text{E}}\approx 70~\unit{\meV}\). Within part of this window, the lowest band is flat and isolated, with a global gap exceeding its bandwidth [Figs.~\hyperref[fig:topological_phase]{\ref*{fig:topological_phase}(b)} and \hyperref[fig:topological_phase]{\ref*{fig:topological_phase}(c)}]. Owing to the neglected diagonal shifts discussed above, the topological window is expected to be shifted toward lower \(V_{\text{E}}\) in the full two-body calculation.

These results show that strained t\ce{MoTe2} hosts an extended topological regime of the lowest exciton band, which can be reached and tuned by the twist angle \(\theta\) and the voltage \(V_{\text{E}}\). Since the lowest band retains a substantial \(\ket{\text{bb}}\) component near \(\boldsymbol{\gamma}\), the exciton states with small COM momentum inside the light cone remain optically bright. Although the coupling to light gives these bright exciton states a finite radiative lifetime, it makes the topological band directly accessible to optical spectroscopy, allowing excitons to be created and detected optically.

In particular, chiral edge states crossing the light cone would appear as additional resonances inside the gap above the lowest band \cite{wu2017topological}, and would provide a direct signature of the topological nature of the exciton bands in optical spectroscopy \cite{li2024imaging,barre2022optical}. Since an edge state is confined to within about one moiré period of the sample edge, its oscillator strength in a diffraction-limited spot of diameter \(d_{\text{spot}}\sim1~\unit{\micro\meter}\) is only of order \(a_{\text{M}}/d_{\text{spot}}\sim 10^{-2}\) of that of the bulk resonance, so resolving it requires an exciton linewidth well below the global gap \(\Delta_{\text{glob}}\). Comparison of photoluminescence and reflectance further provides access to the band dispersion: increasing \(V_{\text{E}}\) lowers the energy of the dark \(\ket{\text{bt}}\) states near \(\boldsymbol{\kappa}_{\text{t}}\) relative to the bright \(\ket{\text{bb}}\) states near \(\boldsymbol{\gamma}\), so that the band minimum moves to \(\boldsymbol{\kappa}_{\text{t}}\). In this regime, the photoluminescence is expected to redshift and weaken \cite{zhang2015experimental}, whereas the reflectance, which probes the bright states near \(\boldsymbol{\gamma}\), remains largely unaffected. Together, these optical signatures offer an experimental route to identifying the topological exciton band and its voltage tunability in t\ce{MoTe2}.

\section{Outlook}
\label{sec:outlook}

We have theoretically studied the exciton band structure and exciton-polaron spectra in t\ce{MoTe2}. We have found that the hybridization between the intralayer and interlayer exciton states is critical to explain the experimental spectra, both in the charge-neutral and hole-doped regimes. Moreover, when the applied displacement field tunes the interlayer exciton into resonance with the intralayer exciton, the lowest-energy exciton band carries a non-zero Chern number. The topology arises from the winding of the pseudo-spin around the Bloch sphere in momentum space, where the pseudo-spin describes the intralayer and interlayer character of the hybridized exciton states. Moving beyond our treatment of the exciton-polaron problem using non-interacting holes, our findings provide the groundwork for understanding the optical signatures of FCI \cite{cai2023signatures,zeng2023thermodynamic,park2023observation,xu2023observation} and anomalous Hall crystal states \cite{sheng2024quantum,liu2025fractional}. The exciton bands that we calculate could be used to capture the ground state of a mobile or localized exciton impurity interacting with correlated hole states using recently developed neural quantum state approaches \cite{carleo2017solving}. Of particular interest would be to predict the strength of the cusps at commensurate fillings of the moiré lattice \cite{cai2023signatures,huber2026optical} and to verify the recent identification of the anyon--trion states \cite{li2026signatures}.

Another exciting future direction would be to investigate the possibility of realizing topologically ordered bosonic FCIs in the flat exciton Chern bands that we predict at \(V_{\mu}=0\) and \(V_{\text{E}}\neq 0\). While the observation of strong on-site repulsion between dipolar interlayer excitons \cite{xiong2023correlated,park2023dipole} and the recent observation of their generalized Wigner crystals \cite{qi2026exciton} indicate that exciton--exciton interactions could be strong enough to realize bosonic FCIs, the finite radiative decay of the topological excitons in our model could limit the attainable exciton density. Even though topological exciton bands as well as bosonic FCI states have been predicted in more complex geometries \cite{wang2011fractional,wu2017topological,xie2024long,froese2025topological,zeng2025topological}, the relatively simple t\ce{MoTe2} structure should allow for higher-quality samples. Finally, another interesting open question is whether the topological hole bands could result in attractive-polaron Chern bands at \(V_{\mu}\neq 0\) and \(V_{\text{E}}=0\).

\begin{acknowledgments}

We thank Markus Perle, Amine Ben Mhenni and Anish Kumar for useful discussions. This work was supported by the Swiss National Science Foundation (SNSF) under Grant No. 2000-1-240035. The authors are grateful to Weijie Li and Xiaodong Xu for providing the t\ce{MoTe2} sample used to obtain the experimental data.

\end{acknowledgments}

\appendix

\section{Exciton calculation}
\label{app:exciton}

To describe the exciton states in the twisted bilayer system, we consider the two-body Hamiltonian
\begin{equation}
    \mathcal{H}_{\text{two-body}}=\mathcal{H}_{+}\oplus\mathcal{H}_{-}+\mathcal{X}_{\text{e--h}},
    \label{eq:H_total_exciton}
\end{equation}
where the subscript \(s=\pm\) labels the \(\pm\vb{K}\) valleys and \(\mathcal{X}_{\text{e--h}}\) is the electron--hole exchange interaction (Appendix~\ref{app:exciton_exchange}), which is the only term coupling the two valleys. The single-valley two-body Hamiltonian without the exchange term is
\begin{equation}
    \mathcal{H}_{s}=\mathcal{H}_{s}^{(\text{e})}+\mathcal{H}_{s}^{(\text{h})}+\mathcal{V}_{\text{e--h}}+\mathcal{S},
    \label{eq:H_single_valley}
\end{equation}
where \(\mathcal{H}_{s}^{(\text{e})}\) and \(\mathcal{H}_{s}^{(\text{h})}\) are the single-particle Hamiltonians of the electron and hole, including the kinetic terms, the moiré potentials, the interlayer tunneling, and the voltage \(V_{\text{E}}\) [Eqs.~\eqref{eq:H_e} and \eqref{eq:H_h}]; \(\mathcal{V}_{\text{e--h}}\) is the electron--hole direct interaction, which depends on whether the electron and hole are in the same or different layers; and \(\mathcal{S}\) is the strain-induced splitting, which shifts \(\ket{\text{bb}}\) and \(\ket{\text{tt}}\) by \(\mp S/2\). The single-valley Hamiltonians of the two valleys are related by time-reversal symmetry, \(\mathcal{H}_{-}=\mathcal{H}_{+}^{*}\), with the complex conjugation taken in real space. For the topological exciton bands in Sec.~\ref{sec:topology}, we additionally include a valley splitting \(\Delta_{\text{Z}}\) between excitons in the two valleys.

To solve the exciton two-body problem, we first obtain the eigenstates of a part of the two-body Hamiltonian that includes the kinetic energy, the direct interaction, and contributions from the moiré potential to the COM motion. These eigenstates are then used as an efficient computational basis to construct and diagonalize the full Hamiltonian.

\subsection{Exciton two-body problem}
\label{app:exciton_two_body}

We first consider the \(+\vb{K}\) valley, and begin by introducing the single-particle Hamiltonians for the conduction and valence bands, both expressed in the electron basis:
\begin{equation}
    \mathcal{H}^{(\text{e})}=\mqty(h_{\text{b}}^{(\text{e})}-V_{\text{E}}/2 & T^{(\text{e})}(\vb{r}_{\text{e}}) \\ T^{(\text{e})\dagger}(\vb{r}_{\text{e}}) & h_{\text{t}}^{(\text{e})}+V_{\text{E}}/2),
    \label{eq:H_e}
\end{equation}
\begin{equation}
    \widetilde{\mathcal{H}}^{(\text{h})}=\mqty(\widetilde{h}_{\text{b}}^{(\text{h})}-V_{\text{E}}/2 & T^{(\text{h})}(\vb{r}_{\text{h}}) \\ T^{(\text{h})\dagger}(\vb{r}_{\text{h}}) & \widetilde{h}_{\text{t}}^{(\text{h})}+V_{\text{E}}/2).
    \label{eq:H_h}
\end{equation}
Here, \(V_{\text{E}}\) is the potential-energy difference between the two layers. The diagonal single-layer terms are
\begin{equation}
    h_{L}^{(\text{e})}
    =
    \frac{\hbar^{2}}{2m_{\text{e}}^{*}}(\vb{k}_{\text{e}}-\boldsymbol{\kappa}_{L})^{2}+V_{L}^{(\text{e})}(\vb{r}_{\text{e}}),
\end{equation}
\begin{equation}
    \widetilde{h}_{L}^{(\text{h})}
    =
    -\frac{\hbar^{2}}{2m_{\text{h}}^{*}}(\vb{k}_{\text{h}}-\boldsymbol{\kappa}_{L})^{2}+V_{L}^{(\text{h})}(\vb{r}_{\text{h}}),
\end{equation}
where \(L=\text{b},\text{t}\) labels the bottom and top layers, respectively, and \(\boldsymbol{\kappa}_{L}\) denotes the corresponding layer-dependent valley center in the MBZ, with \(\boldsymbol{\kappa}_{\text{b}}=\frac{4\pi}{3a_{\text{M}}}(-\frac{\sqrt{3}}{2},-\frac{1}{2})^{T}\) and \(\boldsymbol{\kappa}_{\text{t}}=\frac{4\pi}{3a_{\text{M}}}(-\frac{\sqrt{3}}{2},\frac{1}{2})^{T}\). Including second-harmonic terms, the moiré potentials and interlayer tunneling are written as \cite{wu2019topological,mao2024transfer}
\begin{align}
    V_{L}^{(i)}(\vb{r}_{i})
    &=2V_{1}^{(i)}\sum_{j=1,2,3}
    \cos(\vb{g}_{j}\vdot\vb{r}_{i}+s_{L}\psi^{(i)}) \notag \\
    &~~~+2V_{2}^{(i)}\sum_{j=1,2,3}
    \cos(\vb{g}_{2j}\vdot\vb{r}_{i}),
    \label{eq:V_e_h} \\
    T^{(i)}(\vb{r}_{i})
    &=w_{1}^{(i)}\sum_{j=1,2,3}e^{i(\vb{q}_{j}-\vb{q}_{1})\vdot\vb{r}_{i}} \notag \\
    &~~~+w_{2}^{(i)}\sum_{j=1,2,3}e^{i(\vb{q}_{2j}-\vb{q}_{1})\vdot\vb{r}_{i}},
    \label{eq:T_e_h}
\end{align}
where \(i=\text{e},\text{h}\) labels the conduction and valence bands; \(L=\text{b},\text{t}\) labels the bottom and top layers, with \(s_{\text{b}}=+1\) and \(s_{\text{t}}=-1\); \(\vb{g}_{1}=\frac{4\pi}{\sqrt{3}a_{\text{M}}}(1,0)^{T}\), \(\vb{g}_{j}=C_{3}^{j-1}\vb{g}_{1}\), \(\vb{g}_{21}=\vb{g}_{1}-\vb{g}_{2}\), \(\vb{g}_{2j}=C_{3}^{j-1}\vb{g}_{21}\), \(\vb{q}_{1}=\frac{4\pi}{3a_{\text{M}}}(0,1)^{T}\), \(\vb{q}_{j}=C_{3}^{j-1}\vb{q}_{1}\), \(\vb{q}_{21}=\vb{q}_{1}+\vb{g}_{1}\), \(\vb{q}_{2j}=C_{3}^{j-1}\vb{q}_{21}\), where \(C_{3}^{j-1}\) denotes the counterclockwise rotation by angle \((j-1)2\pi/3\); and \(a_{\text{M}}=\frac{a_{0}}{2\sin(\theta/2)}\) is the moiré lattice constant, with \((a_{0},\,\theta)=(3.52~\unit{\angstrom},\,3.5\unit{\degree})\). The parameters of the continuum model for the electron and hole are obtained from DFT calculations \cite{mao2024transfer} and listed in Table~\ref{tab:params_e_h}.

Through particle--hole transformation, the above valence-band Hamiltonian in the electron basis can be rewritten in the hole basis as
\begin{equation}
    \mathcal{H}^{(\text{h})}=\mqty(h_{\text{b}}^{(\text{h})}+V_{\text{E}}/2 & -T^{(\text{h})\dagger}(\vb{r}_{\text{h}}) \\ -T^{(\text{h})}(\vb{r}_{\text{h}}) & h_{\text{t}}^{(\text{h})}-V_{\text{E}}/2),
\end{equation}
where \(h_{L}^{(\text{h})}=\frac{\hbar^{2}}{2m_{\text{h}}^{*}}(\vb{k}_{\text{h}}+\boldsymbol{\kappa}_{L})^{2
}-V_{L}^{(\text{h})}(\vb{r}_{\text{h}})\).

The electron--hole interaction is described by a generalized Rytova--Keldysh potential \cite{rytova1967screened,keldysh1979coulomb,wagner2025feshbach} derived from Poisson's equation for two identical TMD layers. In momentum space, the intralayer and interlayer Coulomb interactions between two electrons are given by
\begin{equation}
    V_{\text{intra}}(q)=\frac{e^{2}}{2\varepsilon_{\text{r}}\varepsilon_{0}q}\,\frac{(1+r_{0}q)\exp(2dq)-r_{0}q}{(1+r_{0}q)^{2}\exp(2dq)-r_{0}^{2}q^{2}},
\end{equation}
\begin{equation}
    V_{\text{inter}}(q)=\frac{e^{2}}{2\varepsilon_{\text{r}}\varepsilon_{0}q}\,\frac{\exp(dq)}{(1+r_{0}q)^{2}\exp(2dq)-r_{0}^{2}q^{2}},
\end{equation}
where \(e\) is the elementary charge, \(d\) is the distance between the two layers, \(\varepsilon_{\text{r}}\) is the relative dielectric constant, and \(r_{0}\) is the screening length. We take \((d,\,\varepsilon_{\text{r}},\,r_{0})=(7.3~\unit{\angstrom},\,4.4,\,64~\unit{\angstrom}/\varepsilon_{\text{r}})\) throughout \cite{goryca2019revealing}. The corresponding real-space interaction potentials are obtained by numerically Fourier transforming these momentum-space expressions.

\begin{table}[t]
    \caption{Parameters of the continuum model for the electron (e) and hole (h) obtained from DFT calculations \cite{mao2024transfer}. All \(V\) and \(w\) values are in units of \unit{\meV}.}
    \label{tab:params_e_h}
    \vspace{6pt}
    \centering
    \renewcommand{\arraystretch}{1.2}
    \begin{ruledtabular}
    \begin{tabular}{ccccccc}
        & \(m^{*}\,(m_{\text{e}})\) & \(V_{1}\) & \(\psi\,(\unit{\degree})\) & \(w_{1}\) & \(V_{2}\) & \(w_{2}\) \\
        \noalign{\vskip 0.2em}
        \colrule
        \noalign{\vskip 0.2em}
        e & 0.64 & 10.0 & \(-30\) & \(-10.3\) & 1.6 & 3.8 \\
        h & 0.62 & 10.3 & \(-75\) & \(-7.8\) & 2.9 & 6.9 \\
    \end{tabular}
    \end{ruledtabular}
\end{table}

The exciton wave function can be decomposed into four sectors \(\{\ket{\text{bb}},\ket{\text{bt}},\ket{\text{tb}},\ket{\text{tt}}\}\), labeled by the layers of the electron and the hole as in Sec.~\ref{sec:spectra}. We further include a strain-induced splitting \(S\) between the two intralayer exciton states \(\ket{\text{bb}}\) and \(\ket{\text{tt}}\). With the single-particle Hamiltonians, the electron--hole interaction, and the strain-induced splitting, the Schrödinger equation for the exciton becomes a set of coupled equations for the four sectors:
\begin{equation}
    \begin{aligned}
        &E\psi_{\text{bb}}(\vb{r}_{\text{e}},\vb{r}_{\text{h}})= \\
        &\qty(K_{\text{bb}}+V_{\text{b}}^{(\text{e})}(\vb{r}_{\text{e}})-V_{\text{b}}^{(\text{h})}(\vb{r}_{\text{h}})-V_{\text{intra}}(\vb{r})-\frac{S}{2})\psi_{\text{bb}}(\vb{r}_{\text{e}},\vb{r}_{\text{h}}) \\
        &+T^{(\text{e})}(\vb{r}_{\text{e}})\psi_{\text{tb}}(\vb{r}_{\text{e}},\vb{r}_{\text{h}})-T^{(\text{h})\dagger}(\vb{r}_{\text{h}})\psi_{\text{bt}}(\vb{r}_{\text{e}},\vb{r}_{\text{h}}),
    \end{aligned}
    \label{eq:EOM_1}
\end{equation}
\begin{equation}
    \begin{aligned}
        &E\psi_{\text{bt}}(\vb{r}_{\text{e}},\vb{r}_{\text{h}})= \\
        &\qty(K_{\text{bt}}+V_{\text{b}}^{(\text{e})}(\vb{r}_{\text{e}})-V_{\text{t}}^{(\text{h})}(\vb{r}_{\text{h}})-V_{\text{inter}}(\vb{r})-V_{\text{E}})\psi_{\text{bt}}(\vb{r}_{\text{e}},\vb{r}_{\text{h}}) \\
        &+T^{(\text{e})}(\vb{r}_{\text{e}})\psi_{\text{tt}}(\vb{r}_{\text{e}},\vb{r}_{\text{h}})-T^{(\text{h})}(\vb{r}_{\text{h}})\psi_{\text{bb}}(\vb{r}_{\text{e}},\vb{r}_{\text{h}}),
    \end{aligned}
    \label{eq:EOM_2}
\end{equation}
\begin{equation}
    \begin{aligned}
        &E\psi_{\text{tb}}(\vb{r}_{\text{e}},\vb{r}_{\text{h}})= \\
        &\qty(K_{\text{tb}}+V_{\text{t}}^{(\text{e})}(\vb{r}_{\text{e}})-V_{\text{b}}^{(\text{h})}(\vb{r}_{\text{h}})-V_{\text{inter}}(\vb{r})+V_{\text{E}})\psi_{\text{tb}}(\vb{r}_{\text{e}},\vb{r}_{\text{h}}) \\
        &+T^{(\text{e})\dagger}(\vb{r}_{\text{e}})\psi_{\text{bb}}(\vb{r}_{\text{e}},\vb{r}_{\text{h}})-T^{(\text{h})\dagger}(\vb{r}_{\text{h}})\psi_{\text{tt}}(\vb{r}_{\text{e}},\vb{r}_{\text{h}}),
    \end{aligned}
    \label{eq:EOM_3}
\end{equation}
\begin{equation}
    \begin{aligned}
        &E\psi_{\text{tt}}(\vb{r}_{\text{e}},\vb{r}_{\text{h}})= \\
        &\qty(K_{\text{tt}}+V_{\text{t}}^{(\text{e})}(\vb{r}_{\text{e}})-V_{\text{t}}^{(\text{h})}(\vb{r}_{\text{h}})-V_{\text{intra}}(\vb{r})+\frac{S}{2})\psi_{\text{tt}}(\vb{r}_{\text{e}},\vb{r}_{\text{h}}) \\
        &+T^{(\text{e})\dagger}(\vb{r}_{\text{e}})\psi_{\text{bt}}(\vb{r}_{\text{e}},\vb{r}_{\text{h}})-T^{(\text{h})}(\vb{r}_{\text{h}})\psi_{\text{tb}}(\vb{r}_{\text{e}},\vb{r}_{\text{h}}),
    \end{aligned}
    \label{eq:EOM_4}
\end{equation}
where \(K_{LL'}=\frac{\hbar^{2}}{2m_{\text{e}}^{*}}(\vb{k}_{\text{e}}-\boldsymbol{\kappa}_{L})^{2}+\frac{\hbar^{2}}{2m_{\text{h}}^{*}}(\vb{k}_{\text{h}}+\boldsymbol{\kappa}_{L'})^{2}\) are the kinetic terms, and \(\vb{r}=\vb{r}_{\text{h}}-\vb{r}_{\text{e}}\) is the relative coordinate of the electron and hole.

\subsection{COM and relative motion}
\label{app:exciton_com_relative}

The exciton two-body problem can be simplified by separating the COM motion and the relative motion of the electron and hole. This separation allows us to construct an efficient computational basis from product states of the COM and relative-motion eigenstates \cite{kiper2025confined}.

The COM coordinate of the electron and hole is defined as
\begin{equation}
    \vb{R}=\frac{m_{\text{e}}^{*}\vb{r}_{\text{e}}+m_{\text{h}}^{*}\vb{r}_{\text{h}}}{m_{\text{e}}^{*}+m_{\text{h}}^{*}}=\alpha_{\text{e}}\vb{r}_{\text{e}}+\alpha_{\text{h}}\vb{r}_{\text{h}},
\end{equation}
where \(\alpha_{\text{e}}=\frac{m_{\text{e}}^{*}}{m_{\text{e}}^{*}+m_{\text{h}}^{*}}\) and \(\alpha_{\text{h}}=\frac{m_{\text{h}}^{*}}{m_{\text{e}}^{*}+m_{\text{h}}^{*}}\).
Based on the definitions of the COM and relative coordinates, the coupled equations can be transformed from the \((\vb{r}_{\text{e}},\vb{r}_{\text{h}})\) coordinates to the \((\vb{R},\vb{r})\) coordinates using the relation \(\vb{r}_{\text{e}}=\vb{R}-\alpha_{\text{h}}\vb{r}\) and \(\vb{r}_{\text{h}}=\vb{R}+\alpha_{\text{e}}\vb{r}\).

Using the chain rule, i.e., \(\grad_{\vb{r}_{\text{e}}}=-\grad_{\vb{r}}+\alpha_{\text{e}}\grad_{\vb{R}}\), \(\grad_{\vb{r}_{\text{h}}}=\grad_{\vb{r}}+\alpha_{\text{h}}\grad_{\vb{R}}\), the kinetic terms \(K_{LL'}\) can be rewritten as
\begin{equation}
    K_{LL'}=\frac{\hbar^{2}}{2M}(\vb{Q}-\boldsymbol{\delta}_{LL'})^{2}+\frac{\hbar^{2}}{2\mu}(\vb{k}+\alpha_{\text{h}}\boldsymbol{\kappa}_{L}+\alpha_{\text{e}}\boldsymbol{\kappa}_{L'})^{2},
\end{equation}
where \(L,L'\in\{\text{b},\text{t}\}\) label the layers of the electron and hole, respectively; \(M=m_{\text{e}}^{*}+m_{\text{h}}^{*}\) and \(\mu=\frac{m_{\text{e}}^{*}m_{\text{h}}^{*}}{m_{\text{e}}^{*}+m_{\text{h}}^{*}}\) are the total mass and the reduced mass of the electron--hole system, respectively; \(\vb{Q}=-i\grad_{\vb{R}}\) and \(\vb{k}=-i\grad_{\vb{r}}\) are the COM momentum and the relative momentum, respectively; and \(\boldsymbol{\delta}_{\text{bb}}=\boldsymbol{\delta}_{\text{tt}}=0\), \(\boldsymbol{\delta}_{\text{bt}}=-\boldsymbol{\delta}_{\text{tb}}=\boldsymbol{\delta}\), with \(\boldsymbol{\delta}=\boldsymbol{\kappa}_{\text{b}}-\boldsymbol{\kappa}_{\text{t}}\) the momentum shift between the rotated \(\vb{K}\) points of the bottom and top layers.

For each sector \(LL'\) (\(L,L'\in\{\text{b},\text{t}\}\)) in the coupled equations, we decompose the diagonal part of the Hamiltonian as \(\mathcal{H}_{LL'}=\mathcal{H}_{LL'}^{(\text{com})}+\mathcal{H}_{LL'}^{(\text{rel})}+\mathcal{H}_{LL'}^{(\text{res})}\), where \(\mathcal{H}_{LL'}^{(\text{com})}\) and \(\mathcal{H}_{LL'}^{(\text{rel})}\) describe the COM and relative-motion degrees of freedom, respectively. We use the product states constructed from the eigenstates of \(\mathcal{H}_{LL'}^{(\text{com})}\) and \(\mathcal{H}_{LL'}^{(\text{rel})}\) as the computational basis. The residual term \(\mathcal{H}_{LL'}^{(\text{res})}\) couples these basis states within the same sector, while the interlayer tunneling terms couple these basis states between different sectors.

Specifically, the COM and relative-motion Hamiltonians for each sector are given by
\begin{equation}
    \mathcal{H}_{LL'}^{(\text{com})}=\frac{\hbar^{2}}{2M}(\vb{Q}-\boldsymbol{\delta}_{LL'})^{2}+V_{L}^{(\text{e})}(\vb{R})-V_{L'}^{(\text{h})}(\vb{R})+\Delta_{LL'},
    \label{eq:H_com}
\end{equation}
\begin{equation}
    \mathcal{H}_{LL'}^{(\text{rel})}=\frac{\hbar^{2}}{2\mu}(\vb{k}+\alpha_{\text{h}}\boldsymbol{\kappa}_{L}+\alpha_{\text{e}}\boldsymbol{\kappa}_{L'})^{2}-V_{LL'}(\vb{r}),
    \label{eq:H_rel}
\end{equation}
where \(\Delta_{\text{bb}}=-\Delta_{\text{tt}}=-S/2\), \(\Delta_{\text{bt}}=-\Delta_{\text{tb}}=-V_{\text{E}}\); and \(V_{LL'}=V_{\text{intra}}\) for \(L=L'\), \(V_{LL'}=V_{\text{inter}}\) for \(L\neq L'\). The residual term within each sector is given by
\begin{equation}
    \begin{aligned}
        \mathcal{H}_{LL'}^{(\text{res})}
        &=V_{L}^{(\text{e})}(\vb{R}-\alpha_{\text{h}}\vb{r})-V_{L}^{(\text{e})}(\vb{R}) \\
        &~~~-\qty(V_{L'}^{(\text{h})}(\vb{R}+\alpha_{\text{e}}\vb{r})-V_{L'}^{(\text{h})}(\vb{R})).
    \end{aligned}
    \label{eq:H_res}
\end{equation}

For the COM Hamiltonian \(\mathcal{H}_{LL'}^{(\text{com})}\), the moiré periodicity makes the COM momentum \(\vb{Q}\) a good quantum number, defined modulo a moiré reciprocal lattice vector. We therefore diagonalize the Hamiltonian at each \(\vb{Q}\) in the MBZ using the plane-wave basis \(\{\ket{\vb{Q}+\vb{G}}\}\), where \(\vb{G}\) runs over the moiré reciprocal lattice vectors. The resulting Bloch-like eigenstates are labeled by the COM momentum \(\vb{Q}\) and the band index \(n\). They satisfy
\begin{equation}
    \mathcal{H}_{LL'}^{(\text{com})}\ket{\vb{Q},n,LL'}=E_{\vb{Q},n}^{(LL')}\ket{\vb{Q},n,LL'},
    \label{eq:eigen_H_com}
\end{equation}
with
\begin{equation}
    \ket{\vb{Q},n,LL'}=\sum_{\vb{G}}U_{\vb{Q},n}^{(LL')}(\vb{G})\ket{\vb{Q}+\vb{G}},
\end{equation}
where the coefficients \(U_{\vb{Q},n}^{(LL')}(\vb{G})\) are the corresponding eigenvector components obtained from diagonalization.

For the relative-motion Hamiltonian \(\mathcal{H}_{LL'}^{(\text{rel})}\), the constant momentum shift in the kinetic term can be absorbed into a phase factor, reducing the relative-motion problem to a universal form in real space
\begin{equation}
    \qty[-\frac{\hbar^{2}}{2\mu}\qty(\pdv[2]{r}+\frac{1}{r}\pdv{r}+\frac{1}{r^{2}}\pdv[2]{\theta})-V(\vb{r})]\psi(\vb{r})=E\psi(\vb{r}),
    \label{eq:relative_motion}
\end{equation}
where \(V(\vb{r})=V_{LL'}(\vb{r})\) is the intralayer (\(L=L'\)) or interlayer (\(L\neq L'\)) interaction potential. The rotational symmetry of \(V(\vb{r})\) implies that angular momentum is a good quantum number. We therefore separate the angular dependence of the relative-motion wave function as
\begin{equation}
    \bra{\vb{r}}\ket{l,m}=\psi_{l,m}(\vb{r})=\frac{1}{\sqrt{2\pi}}e^{il\theta}R_{l,m}(r),
\end{equation}
where \(l\) is the quantum number that specifies the angular momentum and \(m\) is the quantum number that specifies the radial mode for a given \(l\).

Solving Eq.~\eqref{eq:relative_motion} with \(V(\vb{r})=V_{\text{intra}}(\vb{r})\) and \(V(\vb{r})=V_{\text{inter}}(\vb{r})\) gives the intralayer and interlayer relative-motion eigenenergies and eigenstates, denoted by \((\epsilon_{l,m}^{(00)},\psi_{l,m}^{(00)}(\vb{r}))\) and \((\epsilon_{l,m}^{(01)},\psi_{l,m}^{(01)}(\vb{r}))\), respectively. Restoring the phase factors absorbed in the kinetic terms, the eigenstates of \(\mathcal{H}_{LL'}^{(\text{rel})}\) are given by
\begin{equation}
    \bra{\vb{r}}\ket{l,m,LL'}=\psi_{l,m}^{(LL')}(\vb{r})=e^{-i(\alpha_{\text{h}}\boldsymbol{\kappa}_{L}+\alpha_{\text{e}}\boldsymbol{\kappa}_{L'})\vdot\vb{r}}\psi_{l,m}^{(\xi_{LL'})}(\vb{r}),
\end{equation}
which satisfy
\begin{equation}
    \mathcal{H}_{LL'}^{(\text{rel})}\ket{l,m,LL'}=\epsilon_{l,m}^{(\xi_{LL'})}\ket{l,m,LL'},
    \label{eq:eigen_H_rel}
\end{equation}
where \(\xi_{\text{bb}}=\xi_{\text{tt}}=00\), \(\xi_{\text{bt}}=\xi_{\text{tb}}=01\).

The solutions of the COM problem [Eq.~\eqref{eq:eigen_H_com}] and the relative-motion problem [Eq.~\eqref{eq:eigen_H_rel}] are eigenstates of only the bare \(\mathcal{H}_{LL'}^{(\text{com})}\) [Eq.~\eqref{eq:H_com}] and \(\mathcal{H}_{LL'}^{(\text{rel})}\) [Eq.~\eqref{eq:H_rel}], respectively. In the full Hamiltonian, the residual moiré potentials \(\mathcal{H}_{LL'}^{(\text{res})}\) [Eq.~\eqref{eq:H_res}] couple different combinations \((n,l,m)\) of these eigenstates within the same sector \(LL'\), whereas the interlayer tunneling \(T^{(i)}(\vb{r}_{i})\) (\(i=\text{e},\text{h}\)) [Eqs.~\eqref{eq:H_e} and \eqref{eq:H_h}] couples states in different sectors.

\subsection{Full Hamiltonian in the product basis}
\label{app:exciton_product_basis}

We define the product states constructed from the eigenstates of \(\mathcal{H}_{LL'}^{(\text{com})}\) and \(\mathcal{H}_{LL'}^{(\text{rel})}\) as
\begin{equation}
    \ket{\vb{Q},n,l,m,LL'}=\ket{\vb{Q},n,LL'}\otimes\ket{l,m,LL'},
\end{equation}
which are used as the computational basis for diagonalizing the full exciton Hamiltonian. We truncate the basis by retaining the lowest \(N_{n}\) eigenstates of the COM motion and angular momentum channels with \(\abs{l}<N_{l}\). For each angular momentum channel, we solve the radial problem in a finite Laguerre-polynomial basis and retain the lowest \(N_{m}\) eigenstates, which in general include both bound states and discretized continuum states. The final basis states are thus labeled:
\begin{equation}
    \begin{aligned}
        &n=0,1,\ldots,N_{n}-1, \\
        &l=0,\pm 1,\ldots,\pm (N_{l}-1), \\
        &m=0,1,\ldots,N_{m}-1.
    \end{aligned}
\end{equation}
Including both valleys coupled by the exchange interaction, the full two-body Hamiltonian has a matrix dimension of \(8N_{n}(2N_{l}-1)N_{m}\).

To evaluate the matrix elements in this basis, it is convenient to express the periodic terms in their Fourier components. Generally, for any periodic term \(U^{(x)}(\vb{r}_{x})\) in the coupled equations, where \(x=\text{e or h}\), we write its Fourier expansion as
\begin{equation}
    U^{(x)}(\vb{r}_{x})=\sum_{\vb{g}}\widetilde{U}^{(x)}(\vb{g})e^{i\vb{g}\vdot\vb{r}_{x}},
\end{equation}
where \(\vb{g}\) runs over the moiré reciprocal lattice vectors.

To simplify the notation for the matrix elements, we define the relative-motion form factors
\begin{equation}
    F_{l_{1},m_{1};l_{2},m_{2}}^{(\xi_{1};\xi_{2})}(\vb{q})=\int\dd[2]{\vb{r}}e^{i\vb{q}\vdot\vb{r}}\qty[\psi_{l_{1},m_{1}}^{(\xi_{1})}(\vb{r})]^{*}\psi_{l_{2},m_{2}}^{(\xi_{2})}(\vb{r}),
\end{equation}
with \(\xi_{1},\xi_{2}\in\{00,01\}\), and write \(F^{(\xi)}\equiv F^{(\xi;\xi)}\). Here, \(F^{(00)}\) and \(F^{(01)}\) describe overlaps within the intralayer and interlayer relative-motion states, respectively, whereas \(F^{(00;01)}\) and \(F^{(01;00)}\) describe the mixed overlap between them.

For the residual term \(\mathcal{H}_{LL'}^{(\text{res})}\), the matrix elements are given by
\begin{equation}
    \begin{aligned}
        &\bra{\vb{Q},n_{1},l_{1},m_{1},LL'}\mathcal{H}_{LL'}^{(\text{res})}\ket{\vb{Q},n_{2},l_{2},m_{2},LL'} \\
        =&\sum_{\vb{g}}\qty{\sum_{\vb{G}}\qty[U_{\vb{Q},n_{1}}^{(LL')}(\vb{G})]^{*}U_{\vb{Q},n_{2}}^{(LL')}(\vb{G}-\vb{g})} \\
        &\bigg\{\widetilde{V}_{L}^{(\text{e})}(\vb{g})\Big[F_{l_{1},m_{1};l_{2},m_{2}}^{(LL')}(-\alpha_{\text{h}}\vb{g})-\delta_{l_{1},l_{2}}\delta_{m_{1},m_{2}}\Big] \\
        &-\widetilde{V}_{L'}^{(\text{h})}(\vb{g})\Big[F_{l_{1},m_{1};l_{2},m_{2}}^{(LL')}(\alpha_{\text{e}}\vb{g})-\delta_{l_{1},l_{2}}\delta_{m_{1},m_{2}}\Big]\bigg\},
    \end{aligned}
\end{equation}
with
\begin{equation}
    F_{l_{1},m_{1};l_{2},m_{2}}^{(LL')}(\vb{q})=\int\dd[2]{\vb{r}}e^{i\vb{q}\vdot\vb{r}}\qty[\psi_{l_{1},m_{1}}^{(LL')}(\vb{r})]^{*}\psi_{l_{2},m_{2}}^{(LL')}(\vb{r}).
\end{equation}
Since the bra and ket belong to the same \(LL'\) sector, the phase factors of the relative-motion eigenstates arising from the momentum shift in the kinetic term cancel in their overlap, so that \(F_{l_{1},m_{1};l_{2},m_{2}}^{(LL')}(\vb{q})=F_{l_{1},m_{1};l_{2},m_{2}}^{(\xi_{LL'})}(\vb{q})\).

Interlayer tunneling of the electron or the hole changes the layer configuration of the electron--hole pair, and the corresponding matrix elements involve overlaps between relative-motion states in different layer configurations. The \(\text{bb}\) and \(\text{tb}\) sectors are coupled by interlayer tunneling of the electron, with matrix elements
\begin{equation}
    \begin{aligned}
        &~~~\bra{\vb{Q},n_{1},l_{1},m_{1},\text{bb}}T^{(\text{e})}(\vb{R}-\alpha_{\text{h}}\vb{r})\ket{\vb{Q},n_{2},l_{2},m_{2},\text{tb}} \\
        &=\sum_{\vb{g}}\qty{\sum_{\vb{G}}\qty[U_{\vb{Q},n_{1}}^{(\text{bb})}(\vb{G})]^{*}U_{\vb{Q},n_{2}}^{(\text{tb})}(\vb{G}-\vb{g})} \\
        &~~~~~~~~~~~~\widetilde{T}^{(\text{e})}(\vb{g})F_{l_{1},m_{1};l_{2},m_{2}}^{(00;01)}(-\alpha_{\text{h}}(\vb{g}-\boldsymbol{\delta})),
    \end{aligned}
\end{equation}
and the \(\text{bb}\) and \(\text{bt}\) sectors are coupled by interlayer tunneling of the hole, with matrix elements
\begin{equation}
    \begin{aligned}
        &~~~\bra{\vb{Q},n_{1},l_{1},m_{1},\text{bb}}T^{(\text{h})\dagger}(\vb{R}+\alpha_{\text{e}}\vb{r})\ket{\vb{Q},n_{2},l_{2},m_{2},\text{bt}} \\
        &=\sum_{\vb{g}}\qty{\sum_{\vb{G}}\qty[U_{\vb{Q},n_{1}}^{(\text{bb})}(\vb{G})]^{*}U_{\vb{Q},n_{2}}^{(\text{bt})}(\vb{G}+\vb{g})} \\
        &~~~~~~~~~~~~\qty[\widetilde{T}^{(\text{h})}(\vb{g})]^{*}F_{l_{1},m_{1};l_{2},m_{2}}^{(00;01)}(-\alpha_{\text{e}}(\vb{g}-\boldsymbol{\delta})).
    \end{aligned}
\end{equation}
All other matrix elements between different sectors are obtained analogously.

\subsection{Electron--hole exchange interaction}
\label{app:exciton_exchange}

The matrix element of the exchange interaction between two electron--hole pairs \((c,v)\) and \((c',v')\) is
\begin{equation}
    \mathcal{X}_{\text{e--h}}^{(cv;c'v')}=\int\dd[3]{\vb{x}}\dd[3]{\vb{x}'}\qty[t_{cv}(\vb{x})]^{*}V(\vb{x},\vb{x}')t_{c'v'}(\vb{x}'),
\end{equation}
where \(t_{cv}(\vb{x})=\phi_{v}^{*}(\vb{x})\phi_{c}(\vb{x})\) is the transition density between conduction state \(c\) and valence state \(v\). Neglecting spatial overlap between wave functions in different layers, this product vanishes for bare interlayer electron--hole pairs, which therefore do not contribute directly to the exchange interaction. Retaining only intralayer electron--hole pairs, the exchange matrix element reduces to
\begin{equation}
    \begin{aligned}
        &~~~~\mathcal{X}_{\text{e--h}}^{(cv;c'v')} \\
        &=\int\dd[2]{\vb{R}}\dd[2]{\vb{R}'}\qty[t_{cv}^{(LL)}(\vb{R})]^{*}V_{LL'}(\vb{R},\vb{R}')t_{c'v'}^{(L'L')}(\vb{R}'),
    \end{aligned}
    \label{eq:exchange_integral_2D}
\end{equation}
where \(t_{cv}^{(LL)}(\vb{R})=\qty[\phi_{v}^{L}(\vb{R})]^{*}\phi_{c}^{L}(\vb{R})\) is the transition density between conduction state \(c\) and valence state \(v\) residing in the same layer \(L\). Since the transition density evaluates the electron and hole at the same in-plane position, we use their COM coordinate \(\vb{R}\) in the corresponding expressions.

To include both \(\pm\vb{K}\) valleys, we introduce the valley index \(s=\pm 1\), which also specifies the spin due to spin--valley locking \cite{xiao2012coupled}. Since the moiré potential and interlayer tunneling are included in other terms of the exciton Hamiltonian, here we construct the exchange term using the Bloch states of the underlying atomic lattice, described by the two-band \(\vb{k}\vdot\vb{p}\) Hamiltonian up to first order in \(\vb{k}\) (relative to the valley center \(s\vb{K}\)) \cite{liu2013three},
\begin{equation}
    \mathcal{H}(\vb{k};s)=\mqty(\Delta_{\text{g}}/2 & a_{0}t(sk_{x}-ik_{y}) \\ a_{0}t(sk_{x}+ik_{y}) & -\Delta_{\text{g}}/2),
    \label{eq:H_k_dot_p}
\end{equation}
where the basis states are \(\ket{\psi_{\text{c}}^{s}}=\ket{d_{z^{2}}}\) and \(\ket{\psi_{\text{v}}^{s}}=\frac{1}{\sqrt{2}}\qty(\ket{d_{x^{2}-y^{2}}}+is\ket{d_{xy}})\), \(\Delta_{\text{g}}\) is the band gap at \(\pm\vb{K}\), and \(t\) is the energy parameter. We take \((\Delta_{\text{g}},\,t)=(964.7~\unit{\meV},\,686.3~\unit{\meV})\) for monolayer \ce{MoTe2} \cite{liu2013three}, which yields equal electron and hole masses of \(\hbar^{2}\Delta_{\text{g}}/[2(a_{0}t)^{2}]\approx 0.63\,m_{\text{e}}\). The small deviation from the masses used elsewhere in this work (\(m_{\text{e}}^{*}=0.64\,m_{\text{e}}\) and \(m_{\text{h}}^{*}=0.62\,m_{\text{e}}\); see Table~\ref{tab:params_e_h}) is expected to have a negligible effect on the exchange interaction. Since the bottom and top layers are rotated by \(-\theta/2\) and \(+\theta/2\), respectively, the \(\vb{k}\vdot\vb{p}\) Hamiltonian of each layer is expressed in its own rotated coordinate frame, so that the Bloch states and hence the transition densities of the two layers differ by the corresponding rotation. This rotation only introduces relative phases in the exchange matrix elements and has a negligible effect on the exciton bands.

The Bloch wave functions of the conduction (\(\lambda=\text{c}\)) and valence (\(\lambda=\text{v}\)) bands are given by
\begin{equation}
    \phi_{\lambda}^{(L,s)}(\vb{R};\vb{k}_{\lambda})=\frac{1}{\sqrt{\mathcal{A}}}e^{i\vb{k}_{\lambda}\vdot\vb{R}}u_{\lambda}^{(L,s)}(\vb{k}_{\lambda}),
\end{equation}
where \(u_{\lambda}^{(L,s)}(\vb{k}_{\lambda})\) is the eigenvector of the \(\vb{k}\vdot\vb{p}\) Hamiltonian in layer \(L\) and valley \(s\), expressed in the two-orbital basis defined above, with \(\vb{k}_{\lambda}\) measured relative to the valley center \(s\vb{K}\). The intralayer transition density is therefore
\begin{equation}
    \begin{aligned}
        &~~~~t_{\text{cv}}^{(LL,s)}(\vb{R};\vb{k}_{\text{c}},\vb{k}_{\text{v}}) \\
        &=\frac{1}{\mathcal{A}}e^{i(\vb{k}_{\text{c}}-\vb{k}_{\text{v}})\vdot\vb{R}}\bra{u_{\text{v}}^{(L,s)}(\vb{k}_{\text{v}})}\ket{u_{\text{c}}^{(L,s)}(\vb{k}_{\text{c}})}.
    \end{aligned}
\end{equation}
Introducing the COM momentum \(\vb{P}=\vb{k}_{\text{c}}-\vb{k}_{\text{v}}\) and the relative momentum \(\vb{p}=\alpha_{\text{h}}\vb{k}_{\text{c}}+\alpha_{\text{e}}\vb{k}_{\text{v}}\), we obtain
\begin{equation}
    \vb{k}_{\text{c}}=\vb{p}+\alpha_{\text{e}}\vb{P},
    \qquad
    \vb{k}_{\text{v}}=\vb{p}-\alpha_{\text{h}}\vb{P}.
\end{equation}
The transition density can then be expressed as
\begin{equation}
    \begin{aligned}
        &~~~~t_{\text{cv}}^{(LL,s)}(\vb{R};\vb{P},\vb{p}) \\
        &=\frac{1}{\mathcal{A}}e^{i\vb{P}\vdot\vb{R}}\bra{u_{\text{v}}^{(L,s)}(\vb{p}-\alpha_{\text{h}}\vb{P})}\ket{u_{\text{c}}^{(L,s)}(\vb{p}+\alpha_{\text{e}}\vb{P})}.
    \end{aligned}
\end{equation}

The exciton state with COM momentum \(\vb{P}\), relative-motion angular quantum number \(l\), and radial quantum number \(m\) is
\begin{equation}
    \ket{\vb{P},l,m,LL,s}
    =\frac{1}{\sqrt{\mathcal{A}}}
    \sum_{\vb{p}}\widetilde{\psi}_{l,m}^{(00)}(\vb{p})
    \ket{\vb{P},\vb{p},LL,s},
\end{equation}
where \(\vb{p}\) is the relative momentum measured from the valley center of layer \(L\), and \(\widetilde{\psi}_{l,m}^{(00)}(\vb{p})\) is the corresponding relative-motion wave function in momentum space, obtained from \(\psi_{l,m}^{(00)}(\vb{r})\) through
\begin{equation}
    \widetilde{\psi}_{l,m}^{(00)}(\vb{p})=\int\dd[2]{\vb{r}}e^{i\vb{p}\vdot\vb{r}}\psi_{l,m}^{(00)}(\vb{r}).
\end{equation}
The transition density of this exciton state is obtained by summing the transition densities of the constituent electron--hole pairs, weighted by their relative-motion amplitudes:
\begin{equation}
    \begin{aligned}
        t_{l,m}^{(LL,s)}(\vb{R};\vb{P})
        &=\frac{1}{\sqrt{\mathcal{A}}}\sum_{\vb{p}}\widetilde{\psi}_{l,m}^{(00)}(\vb{p})t_{\text{cv}}^{(LL,s)}(\vb{R};\vb{P},\vb{p}) \\
        &\equiv\frac{1}{\sqrt{\mathcal{A}}}e^{i\vb{P}\vdot\vb{R}}d_{l,m}^{(LL,s)}(\vb{P}),
    \end{aligned}
\end{equation}
with the Fourier amplitude of the transition density,
\begin{equation}
    \begin{aligned}
        &~~~~d_{l,m}^{(LL,s)}(\vb{P}) \\
        &=\frac{1}{\mathcal{A}}\sum_{\vb{p}}\widetilde{\psi}_{l,m}^{(00)}(\vb{p})\bra{u_{\text{v}}^{(L,s)}(\vb{p}-\alpha_{\text{h}}\vb{P})}\ket{u_{\text{c}}^{(L,s)}(\vb{p}+\alpha_{\text{e}}\vb{P})}.
    \end{aligned}
    \label{eq:transition_density_fourier}
\end{equation}

Consider two exciton states with COM momenta \(\vb{P}=\vb{Q}+\vb{G}\) and \(\vb{P}'=\vb{Q}'+\vb{G}'\), where \(\vb{Q}\) and \(\vb{Q}'\) are quasi-momenta in the first MBZ, and \(\vb{G}\) and \(\vb{G}'\) are moiré reciprocal lattice vectors. Substituting their transition densities into Eq.~\eqref{eq:exchange_integral_2D} gives
\begin{equation}
    \begin{aligned}
        &\bra{\vb{Q}+\vb{G},l_{1},m_{1},L_{1}L_{1},s_{1}}
        \mathcal{X}_{\text{e--h}}
        \ket{\vb{Q}'+\vb{G}',l_{2},m_{2},L_{2}L_{2},s_{2}} \\
        &=\frac{1}{\mathcal{A}}
        \qty[d_{l_{1},m_{1}}^{(L_{1}L_{1},s_{1})}
        (\vb{Q}+\vb{G})]^{*}
        d_{l_{2},m_{2}}^{(L_{2}L_{2},s_{2})}
        (\vb{Q}'+\vb{G}') \\
        &~~~~\int\dd[2]{\vb{R}}\dd[2]{\vb{R}'}
        e^{-i(\vb{Q}+\vb{G})\vdot\vb{R}}
        V_{L_{1}L_{2}}(\vb{R}-\vb{R}')
        e^{i(\vb{Q}'+\vb{G}')\vdot\vb{R}'}.
    \end{aligned}
    \label{eq:exchange_element_integral}
\end{equation}
Using the Fourier representation
\begin{equation}
    V_{L_{1}L_{2}}(\vb{R}-\vb{R}')
    =\frac{1}{\mathcal{A}}\sum_{\vb{q}}
    V_{L_{1}L_{2}}(\vb{q})
    e^{i\vb{q}\vdot(\vb{R}-\vb{R}')},
\end{equation}
the spatial integrals yield
\begin{equation}
    \begin{aligned}
        &~~~~\frac{1}{\mathcal{A}}
        \int\dd[2]{\vb{R}}\dd[2]{\vb{R}'}
        e^{-i(\vb{Q}+\vb{G})\vdot\vb{R}}
        V_{L_{1}L_{2}}(\vb{R}-\vb{R}')
        e^{i(\vb{Q}'+\vb{G}')\vdot\vb{R}'} \\
        &=\sum_{\vb{q}}V_{L_{1}L_{2}}(\vb{q})
        \delta_{\vb{q},\vb{Q}+\vb{G}}
        \delta_{\vb{q},\vb{Q}'+\vb{G}'} \\
        &=\delta_{\vb{Q},\vb{Q}'}
        \delta_{\vb{G},\vb{G}'}
        V_{L_{1}L_{2}}(\vb{Q}+\vb{G}).
    \end{aligned}
\end{equation}
Thus, conservation of the COM momentum follows directly from translational invariance of the interaction. Substituting this result into Eq.~\eqref{eq:exchange_element_integral}, the exchange matrix element becomes
\begin{equation}
    \begin{aligned}
        &\bra{\vb{Q}+\vb{G},l_{1},m_{1},L_{1}L_{1},s_{1}}
        \mathcal{X}_{\text{e--h}}
        \ket{\vb{Q}'+\vb{G}',l_{2},m_{2},L_{2}L_{2},s_{2}} \\
        &=\qty[d_{l_{1},m_{1}}^{(L_{1}L_{1},s_{1})}
        (\vb{Q}+\vb{G})]^{*}
        d_{l_{2},m_{2}}^{(L_{2}L_{2},s_{2})}
        (\vb{Q}+\vb{G}) \\
        &~~~~\delta_{\vb{Q},\vb{Q}'}
        \delta_{\vb{G},\vb{G}'}
        V_{L_{1}L_{2}}(\vb{Q}+\vb{G}).
    \end{aligned}
    \label{eq:exchange_element}
\end{equation}

We expand the exciton state with conserved COM quasi-momentum \(\vb{Q}\) and band index \(n\) in the plane-wave basis:
\begin{equation}
    \ket{\vb{Q},n,l,m,LL,s}
    =\sum_{\vb{G}}U_{\vb{Q},n}^{(LL,s)}(\vb{G})
    \ket{\vb{Q}+\vb{G},l,m,LL,s}.
\end{equation}
Projecting the exchange interaction onto these COM eigenstates gives
\begin{equation}
    \begin{aligned}
      &\bra{\vb{Q},n_{1},l_{1},m_{1},L_{1}L_{1},s_{1}}
      \mathcal{X}_{\text{e--h}}
      \ket{\vb{Q},n_{2},l_{2},m_{2},L_{2}L_{2},s_{2}} \\
      &=\sum_{\vb{G}}\qty[U_{\vb{Q},n_{1}}^{(L_{1}L_{1},s_{1})}(\vb{G})]^{*}U_{\vb{Q},n_{2}}^{(L_{2}L_{2},s_{2})}(\vb{G})V_{L_{1}L_{2}}(\vb{Q}+\vb{G}) \\
      &~~~~~~~~~\qty[d_{l_{1},m_{1}}^{(L_{1}L_{1},s_{1})}(\vb{Q}+\vb{G})]^{*}d_{l_{2},m_{2}}^{(L_{2}L_{2},s_{2})}(\vb{Q}+\vb{G})
    \end{aligned}
\end{equation}

The full exciton two-body Hamiltonian in Eq.~\eqref{eq:H_total_exciton} is then constructed by combining the diagonal COM and relative-motion energies with the matrix elements of the residual moiré potential, interlayer tunneling, and the electron--hole exchange interaction derived above. Diagonalizing this Hamiltonian yields the exciton spectra and band structures presented in the main text. Using \((N_{n},N_{l},N_{m})=(26,4,6)\), the energies of the lowest ten exciton bands at \(\boldsymbol{\gamma}\) in Figs.~\hyperref[fig:exciton_bands_2state_exchange]{\ref*{fig:exciton_bands_2state_exchange}(c)} and \hyperref[fig:exciton_bands_2state_exchange]{\ref*{fig:exciton_bands_2state_exchange}(d)} differ by less than \(0.1~\unit{\meV}\) from those obtained with a larger basis \((N_{n},N_{l},N_{m})=(60,7,60)\). The exciton spectra are calculated with a Lorentzian broadening of \(\eta=1~\unit{\meV}\).

For an exciton eigenstate of the full two-body Hamiltonian with quasi-momentum \(\vb{Q}\), written as \(\ket{\Psi_{\vb{Q}}}=\sum_{s,L,L',n,l,m}C_{n,l,m}^{(LL',s)}\ket{\vb{Q},n,l,m,LL',s}\), the expectation value of the exchange interaction is a sum of the intralayer contributions from all COM momenta \(\vb{Q}+\vb{G}\),
\begin{equation}
    \begin{aligned}
        &~~~~\bra{\Psi_{\vb{Q}}}\mathcal{X}_{\text{e--h}}\ket{\Psi_{\vb{Q}}} \\
        &=\sum_{\vb{G}}\sum_{L_{1},L_{2}}V_{L_{1}L_{2}}(\vb{Q}+\vb{G})\qty[\rho_{L_{1}}(\vb{Q}+\vb{G})]^{*}\rho_{L_{2}}(\vb{Q}+\vb{G}),
    \end{aligned}
    \label{eq:exchange_expectation}
\end{equation}
with the Fourier amplitude of the transition density, obtained by summing \(d_{l,m}^{(LL,s)}\) in Eq.~\eqref{eq:transition_density_fourier} over the basis components of \(\ket{\Psi_{\vb{Q}}}\),
\begin{equation}
    \rho_{L}(\vb{Q}+\vb{G})=\sum_{s,n,l,m}C_{n,l,m}^{(LL,s)}U_{\vb{Q},n}^{(LL,s)}(\vb{G})\,d_{l,m}^{(LL,s)}(\vb{Q}+\vb{G}).
\end{equation}
At \(\boldsymbol{\gamma}\), the \(\vb{G}=0\) term vanishes since \(d_{l,m}^{(LL,s)}(\vb{P})\to0\) for \(\vb{P}\to0\), so the exchange interaction arises entirely from the \(\vb{G}\neq 0\) contributions. Since the two lowest exciton levels at \(\boldsymbol{\gamma}\) carry less than \(10\%\) of their weight at finite COM momenta, the resulting energy shifts are small: the exchange interaction raises their energies by about \(0.4\) and \(0.6~\unit{\meV}\), increasing their splitting by less than \(0.2~\unit{\meV}\), which is much smaller than the splitting due to the second-order tunneling through the interlayer excitons discussed in Sec.~\ref{sec:spectra}. Thus, the exchange interaction is not the main origin of the splitting between the two branches observed in the exciton spectra.

\section{Exciton continuum model}
\label{app:continuum}

The exciton continuum model describes the low-energy exciton bands in the subspace of the bare 1s relative-motion states. Its Hamiltonian has the same structure as the two-body Hamiltonian in Eq.~\eqref{eq:H_total_exciton},
\begin{equation}
    \mathcal{H}^{(\text{X})}=\mathcal{H}_{+}^{(\text{X})}\oplus\mathcal{H}_{-}^{(\text{X})}+\mathcal{X}^{(\text{X})},
    \label{eq:H_continuum_full}
\end{equation}
where \(\mathcal{H}_{\pm}^{(\text{X})}\) are the single-valley Hamiltonians, related by time-reversal symmetry, and \(\mathcal{X}^{(\text{X})}\) is the electron--hole exchange interaction between the intralayer 1s excitons. In the four-state model, which retains the 1s states of all four layer configurations \(\{\ket{\text{bb}},\ket{\text{bt}},\ket{\text{tb}},\ket{\text{tt}}\}\), the single-valley Hamiltonian reads
\begin{equation}
    \mathcal{H}_{+}^{(\text{X})}=\bigoplus_{LL'}\mathcal{H}_{LL'}^{(\text{X})}+\mathcal{V}_{\text{moiré}}^{(\text{X})},
    \label{eq:H_4state}
\end{equation}
where the diagonal part \(\mathcal{H}_{LL'}^{(\text{X})}\) contains the COM kinetic energy, the bare 1s energy, the strain-induced splitting, and the voltage \(V_{\text{E}}\), and \(\mathcal{V}_{\text{moiré}}^{(\text{X})}\) contains the effective moiré potentials and interlayer tunneling [Eq.~\eqref{eq:H_moire_X}].

Eliminating the interlayer excitons \(\ket{\text{bt}}\) and \(\ket{\text{tb}}\) from the four-state model yields the two-state model in Eq.~\eqref{eq:H_2state} for the intralayer excitons \(\ket{\text{bb}}\) and \(\ket{\text{tt}}\). The two-state model is used for the polaron calculation in Sec.~\ref{sec:polaron}, where the interlayer excitons remain detuned from the intralayer excitons and enter only through the effective parameters. The four-state model is used for the topological exciton bands in Sec.~\ref{sec:topology}, where the interlayer excitons are tuned into resonance with the intralayer excitons and must therefore be retained.

In the following, we first evaluate the matrix elements of the moiré potentials and interlayer tunneling in the relative-motion basis (Appendix~\ref{app:continuum_matrix_elements}), and then construct the four-state and two-state models by projection onto the bare 1s states (Appendix~\ref{app:continuum_models}). We then include the contributions of the excluded states by Löwdin partitioning, which renormalizes the parameters and adds the constant energy shifts \(\delta E_{LL'}^{(\text{X})}\) (Appendix~\ref{app:effective_parameters}), and finally derive the exchange term \(\mathcal{X}^{(\text{X})}\) (Appendix~\ref{app:continuum_exchange}).

\subsection{Matrix elements in the relative-motion basis}
\label{app:continuum_matrix_elements}

We construct the exciton continuum model by projecting the electron and hole moiré potentials and interlayer tunneling onto the bare relative-motion states. In the plane-wave basis for the COM motion, the electron and hole moiré potentials have the matrix elements:
\begin{equation}
    \begin{aligned}
        &\bra{\vb{Q},\vb{G},l_{1},m_{1},LL'}V_{L}^{(\text{e})}(\vb{R}-\alpha_{\text{h}}\vb{r})\ket{\vb{Q},\vb{G}',l_{2},m_{2},LL'} \\
        &=\sum_{\vb{g}}\delta_{\vb{G}',\vb{G}-\vb{g}}\widetilde{V}_{L}^{(\text{e})}(\vb{g})F_{l_{1},m_{1};l_{2},m_{2}}^{(LL')}(-\alpha_{\text{h}}\vb{g}),
    \end{aligned}
\end{equation}
\begin{equation}
    \begin{aligned}
        &\bra{\vb{Q},\vb{G},l_{1},m_{1},LL'}V_{L'}^{(\text{h})}(\vb{R}+\alpha_{\text{e}}\vb{r})\ket{\vb{Q},\vb{G}',l_{2},m_{2},LL'} \\
        &=\sum_{\vb{g}}\delta_{\vb{G}',\vb{G}-\vb{g}}\widetilde{V}_{L'}^{(\text{h})}(\vb{g})F_{l_{1},m_{1};l_{2},m_{2}}^{(LL')}(\alpha_{\text{e}}\vb{g}).
    \end{aligned}
\end{equation}
Combining the electron and hole contributions, the moiré potential for an electron--hole pair in the layer configuration \(LL'\) is
\begin{equation}
    V_{LL'}^{(\text{eh})}=V_{L}^{(\text{e})}(\vb{R}-\alpha_{\text{h}}\vb{r})-V_{L'}^{(\text{h})}(\vb{R}+\alpha_{\text{e}}\vb{r}),
\end{equation}
whose matrix elements are therefore
\begin{equation}
    \begin{aligned}
        &\bra{\vb{Q},\vb{G},l_{1},m_{1},LL'}V_{LL'}^{(\text{eh})}\ket{\vb{Q},\vb{G}',l_{2},m_{2},LL'} \\
        &=\sum_{\vb{g}}\delta_{\vb{G}',\vb{G}-\vb{g}}\Big[\widetilde{V}_{L}^{(\text{e})}(\vb{g})F_{l_{1},m_{1};l_{2},m_{2}}^{(LL')}(-\alpha_{\text{h}}\vb{g}) \\
        &~~~~~~~~~~~~~~~~~~~~-\widetilde{V}_{L'}^{(\text{h})}(\vb{g})F_{l_{1},m_{1};l_{2},m_{2}}^{(LL')}(\alpha_{\text{e}}\vb{g})\Big].
    \end{aligned}
\end{equation}

In the plane-wave basis, the matrix elements coupling the \(\text{bb}\) and \(\text{tb}\) sectors through interlayer tunneling of the electron are
\begin{equation}
    \begin{aligned}
    &~~~\bra{\vb{Q},\vb{G},l_{1},m_{1},\text{bb}}T^{(\text{e})}(\vb{R}-\alpha_{\text{h}}\vb{r})\ket{\vb{Q},\vb{G}',l_{2},m_{2},\text{tb}} \\
    &=\sum_{\vb{g}}\delta_{\vb{G}',\vb{G}-\vb{g}}\widetilde{T}^{(\text{e})}(\vb{g})F_{l_{1},m_{1};l_{2},m_{2}}^{(00;01)}(-\alpha_{\text{h}}(\vb{g}-\boldsymbol{\delta})),
    \end{aligned}
\end{equation}
and those coupling the \(\text{bb}\) and \(\text{bt}\) sectors through interlayer tunneling of the hole are
\begin{equation}
    \begin{aligned}
    &~~~\bra{\vb{Q},\vb{G},l_{1},m_{1},\text{bb}}T^{(\text{h})\dagger}(\vb{R}+\alpha_{\text{e}}\vb{r})\ket{\vb{Q},\vb{G}',l_{2},m_{2},\text{bt}} \\
    &=\sum_{\vb{g}}\delta_{\vb{G}',\vb{G}+\vb{g}}\qty[\widetilde{T}^{(\text{h})}(\vb{g})]^{*}F_{l_{1},m_{1};l_{2},m_{2}}^{(00;01)}(-\alpha_{\text{e}}(\vb{g}-\boldsymbol{\delta})).
    \end{aligned}
\end{equation}
All other matrix elements between different sectors are obtained analogously.

\subsection{Four-state and two-state continuum models}
\label{app:continuum_models}

Collecting these contributions, the moiré potentials and interlayer tunneling of the electron--hole Hamiltonian in the basis \(\{\ket{\text{bb}},\ket{\text{bt}},\ket{\text{tb}},\ket{\text{tt}}\}\) take the form
\begin{equation}
    \mathcal{V}_{\text{moiré}}^{(\text{eh})}=\mqty(V_{\text{bb}}^{(\text{eh})} & -T^{(\text{h})\dagger} & T^{(\text{e})} & 0 \\ -T^{(\text{h})} & V_{\text{bt}}^{(\text{eh})} & 0 & T^{(\text{e})} \\ T^{(\text{e})\dagger} & 0 & V_{\text{tb}}^{(\text{eh})} & -T^{(\text{h})\dagger} \\ 0 & T^{(\text{e})\dagger} & -T^{(\text{h})} & V_{\text{tt}}^{(\text{eh})}).
    \label{eq:H_moire_eh}
\end{equation}
Projecting onto the lowest bare 1s relative-motion state \(\ket{l=0,m=0,LL'}\) in each layer configuration \(LL'\) gives the corresponding terms of the four-state exciton continuum model,
\begin{equation}
    \mathcal{V}_{\text{moiré}}^{(\text{X})}=\mqty(V_{\text{bb}}^{(\text{X})} & -T_{\text{h}}^{(\text{X})\dagger} & T_{\text{e}}^{(\text{X})} & 0 \\ -T_{\text{h}}^{(\text{X})} & V_{\text{bt}}^{(\text{X})} & 0 & T_{\text{e}}^{(\text{X})} \\ T_{\text{e}}^{(\text{X})\dagger} & 0 & V_{\text{tb}}^{(\text{X})} & -T_{\text{h}}^{(\text{X})\dagger} \\ 0 & T_{\text{e}}^{(\text{X})\dagger} & -T_{\text{h}}^{(\text{X})} & V_{\text{tt}}^{(\text{X})}).
    \label{eq:H_moire_X}
\end{equation}
The diagonal part of Eq.~\eqref{eq:H_4state} follows from the COM Hamiltonians \(\mathcal{H}_{LL'}^{(\text{com})}\) in Appendix~\ref{app:exciton_com_relative},
\begin{equation}
    \mathcal{H}_{LL'}^{(\text{X})}=\frac{\hbar^{2}}{2M}(\vb{Q}-\boldsymbol{\delta}_{LL'})^{2}+\Delta_{LL'}+E_{\text{1s}}^{(LL')},
\end{equation}
where \(E_{\text{1s}}^{(LL')}\) is the energy of the bare 1s relative-motion state of the layer configuration \(LL'\), given by the lowest eigenvalue of Eq.~\eqref{eq:relative_motion}: \(E_{\text{1s}}^{(LL')}=E_{\text{1s}}^{(\text{intra})}\equiv\epsilon_{0,0}^{(00)}\) for \(L=L'\), \(E_{\text{1s}}^{(LL')}=E_{\text{1s}}^{(\text{inter})}\equiv\epsilon_{0,0}^{(01)}\) for \(L\neq L'\).

Including second-harmonic terms, the effective moiré potentials and interlayer tunneling are written as
\begin{align}
    V_{LL'}^{(\text{X})}(\vb{R})
    &=2V_{1,LL'}^{(\text{X})}\sum_{j=1,2,3}\cos(\vb{g}_{j}\vdot\vb{R}+\psi_{LL'}^{(\text{X})}) \notag \\
    &~~~+2V_{2,LL'}^{(\text{X})}\sum_{j=1,2,3}\cos(\vb{g}_{2j}\vdot\vb{R}),
    \label{eq:V_X_4state} \\
    T_{i}^{(\text{X})}(\vb{R})
    &=w_{1,i}^{(\text{X})}\sum_{j=1,2,3}e^{i(\vb{q}_{j}-\vb{q}_{1})\vdot\vb{R}} \notag \\
    &~~~+w_{2,i}^{(\text{X})}\sum_{j=1,2,3}e^{i(\vb{q}_{2j}-\vb{q}_{1})\vdot\vb{R}}.
    \label{eq:T_X_4state}
\end{align}
Here, \(T_{i}^{(\text{X})}\) describes the coupling between intralayer and interlayer excitons induced by electron (\(i=\text{e}\)) or hole (\(i=\text{h}\)) tunneling. The parameters obtained by projection onto the bare 1s exciton states are listed in Table~\ref{tab:params_4state_projection}.

Eliminating the interlayer exciton states \(\ket{\text{bt}}\) and \(\ket{\text{tb}}\) (see Appendix~\ref{app:effective_parameters}) yields the two-state model in Eq.~\eqref{eq:H_2state} for the intralayer excitons \(\ket{\text{bb}}\) and \(\ket{\text{tt}}\). Since the interlayer tunneling in Eq.~\eqref{eq:H_moire_X} does not directly couple the two intralayer excitons, the effective coupling between them arises from consecutive electron and hole tunneling through the interlayer excitons. Including second-harmonic terms, the effective moiré potentials and interlayer tunneling take the form
\begin{equation}
    \begin{aligned}
        V_{L}^{(\text{X})}(\vb{R})
        &=2V_{1}^{(\text{X})}\sum_{j=1,2,3}\cos(\vb{g}_{j}\vdot\vb{R}+s_{L}\psi^{(\text{X})}) \\
        &~~~+2V_{2}^{(\text{X})}\sum_{j=1,2,3}\cos(\vb{g}_{2j}\vdot\vb{R}),
    \end{aligned}
    \label{eq:V_X_2state}
\end{equation}
\begin{equation}
    \begin{aligned}
        T^{(\text{X})}(\vb{R})
        &=w_{0}^{(\text{X})} \\
        &+w_{1,+}^{(\text{X})}\sum_{j=1,2,3}e^{i\vb{g}_{j}\vdot\vb{R}}+w_{1,-}^{(\text{X})}\sum_{j=1,2,3}e^{-i\vb{g}_{j}\vdot\vb{R}} \\
        &+w_{2,+}^{(\text{X})}\sum_{j=1,2,3}e^{i\vb{g}_{2j}\vdot\vb{R}}+w_{2,-}^{(\text{X})}\sum_{j=1,2,3}e^{-i\vb{g}_{2j}\vdot\vb{R}}.
    \end{aligned}
    \label{eq:T_X_2state}
\end{equation}
The simplified model used in the main text retains only the first term in each expression, i.e., the first-harmonic moiré potential and the constant interlayer tunneling, since the remaining terms are small compared with \(V_{1}^{(\text{X})}\) and \(w_{0}^{(\text{X})}\) (Table~\ref{tab:params_2state}) and barely change the bands [Fig.~\ref{fig:exciton_bands_4state_2state}].

\subsection{Effective parameters beyond bare projection}
\label{app:effective_parameters}

\begin{table}[p]
    \caption{Parameters of the four-state exciton continuum model at \(\theta=3.5\unit{\degree}\), obtained by Löwdin partitioning at \(V_{\text{E}}=0\). All \(\delta E\), \(V\), and \(w\) values are in units of \unit{\meV}.}
    \label{tab:params_4state_Green}
    \vspace{3pt}
    \centering
    \renewcommand{\arraystretch}{1.2}

    \begin{ruledtabular}
    \begin{tabular}{cccc}
        \(\delta E_{\text{bb}}^{(\text{X})}\) & \(\delta E_{\text{bt}}^{(\text{X})}\) & \(\delta E_{\text{tb}}^{(\text{X})}\) & \(\delta E_{\text{tt}}^{(\text{X})}\) \\
        \noalign{\vskip 0.2em}
        \colrule
        \noalign{\vskip 0.2em}
        \(-5.45\) & \(-6.72\) & \(-6.72\) & \(-5.45\) \\
    \end{tabular}
    \end{ruledtabular}

    \vspace{3pt}

    \begin{ruledtabular}
    \begin{tabular}{cccc}
        Potential & \(V_{1}\) & \(\psi\,(\unit{\degree})\) & \(V_{2}\) \\
        \noalign{\vskip 0.2em}
        \colrule
        \noalign{\vskip 0.2em}
        \(V_{\text{bb}}^{(\text{X})}\) & 6.37 & \(+36.2\) & \(-0.145\) \\
        \(V_{\text{bt}}^{(\text{X})}\) & 8.27 & \(-66.7\) & \(-0.341\) \\
        \(V_{\text{tb}}^{(\text{X})}\) & 8.27 & \(+66.7\) & \(-0.341\) \\
        \(V_{\text{tt}}^{(\text{X})}\) & 6.37 & \(-36.2\) & \(-0.145\) \\
    \end{tabular}
    \end{ruledtabular}

    \vspace{3pt}

    \begin{ruledtabular}
    \begin{tabular}{ccc}
        Tunneling & \(w_{1}\) & \(w_{2}\) \\
        \noalign{\vskip 0.2em}
        \colrule
        \noalign{\vskip 0.2em}
        \(T_{\text{e}}^{(\text{X})}\) & \(-7.78\) & 2.24 \\
        \(T_{\text{h}}^{(\text{X})}\) & \(-5.94\) & 3.61 \\
    \end{tabular}
    \end{ruledtabular}

    \vspace{3pt}

    \caption{Parameters of the four-state exciton continuum model at \(\theta=3.5\unit{\degree}\), obtained by projection onto the bare 1s exciton states. The diagonal energy shifts \(\delta E_{LL'}^{(\text{X})}\) vanish in this method. All \(V\) and \(w\) values are in units of \unit{\meV}.}
    \label{tab:params_4state_projection}
    \vspace{3pt}
    \centering
    \renewcommand{\arraystretch}{1.2}

    \begin{ruledtabular}
    \begin{tabular}{cccc}
        Potential & \(V_{1}\) & \(\psi\,(\unit{\degree})\) & \(V_{2}\) \\
        \noalign{\vskip 0.2em}
        \colrule
        \noalign{\vskip 0.2em}
        \(V_{\text{bb}}^{(\text{X})}\) & 6.33 & \(+38.7\) & \(-0.694\) \\
        \(V_{\text{bt}}^{(\text{X})}\) & 8.06 & \(-67.2\) & \(-0.173\) \\
        \(V_{\text{tb}}^{(\text{X})}\) & 8.06 & \(+67.2\) & \(-0.173\) \\
        \(V_{\text{tt}}^{(\text{X})}\) & 6.33 & \(-38.7\) & \(-0.694\) \\
    \end{tabular}
    \end{ruledtabular}

    \vspace{3pt}

    \begin{ruledtabular}
    \begin{tabular}{ccc}
        Tunneling & \(w_{1}\) & \(w_{2}\) \\
        \noalign{\vskip 0.2em}
        \colrule
        \noalign{\vskip 0.2em}
        \(T_{\text{e}}^{(\text{X})}\) & \(-7.96\) & 2.11 \\
        \(T_{\text{h}}^{(\text{X})}\) & \(-5.98\) & 3.73 \\
    \end{tabular}
    \end{ruledtabular}

    \vspace{3pt}

    \caption{Parameters of the two-state exciton continuum model at \(\theta=3.5\unit{\degree}\), obtained by Löwdin partitioning at \(V_{\text{E}}=0\). All \(\delta E\), \(V\), and \(w\) values are in units of \unit{\meV}.}
    \label{tab:params_2state}
    \vspace{3pt}
    \centering
    \renewcommand{\arraystretch}{1.2}

    \begin{ruledtabular}
    \begin{tabular}{ccccc}
        \(\delta E_{\text{bb}}^{(\text{X})}\) & \(\delta E_{\text{tt}}^{(\text{X})}\) & \(V_{1}\) & \(\psi\,(\unit{\degree})\) & \(V_{2}\) \\
        \noalign{\vskip 0.2em}
        \colrule
        \noalign{\vskip 0.2em}
        \(-9.31\) & \(-9.31\) & 6.17 & 37.9 & 0.243 \\
    \end{tabular}
    \end{ruledtabular}

    \vspace{3pt}

    \begin{ruledtabular}
    \begin{tabular}{ccccc}
        \(w_{0}\) & \(w_{1,+}\) & \(w_{1,-}\) & \(w_{2,+}\) & \(w_{2,-}\) \\
        \noalign{\vskip 0.2em}
        \colrule
        \noalign{\vskip 0.2em}
        3.96 & 0.292 & 0.292 & \(-0.777\) & \(-0.554\) \\
    \end{tabular}
    \end{ruledtabular}

    \vspace{3pt}

    \caption{Parameters of the simplified two-state exciton continuum model at \(\theta=3.5\unit{\degree}\), obtained from Table~\ref{tab:params_2state} by retaining only the first-harmonic moiré potential and the constant interlayer tunneling. All \(\delta E\), \(V\), and \(w\) values are in units of \unit{\meV}.}
    \label{tab:params_2state_first_harmonic}
    \vspace{3pt}
    \centering
    \renewcommand{\arraystretch}{1.2}
    \begin{ruledtabular}
    \begin{tabular}{ccccc}
        \(\delta E_{\text{bb}}^{(\text{X})}\) & \(\delta E_{\text{tt}}^{(\text{X})}\) & \(V_{1}\) & \(\psi\,(\unit{\degree})\) & \(w_{0}\) \\
        \noalign{\vskip 0.2em}
        \colrule
        \noalign{\vskip 0.2em}
        \(-9.31\) & \(-9.31\) & 6.17 & 37.9 & 3.96 \\
    \end{tabular}
    \end{ruledtabular}
\end{table}

\begin{figure}[p]
    \centering
    \includegraphics[width=1\linewidth]{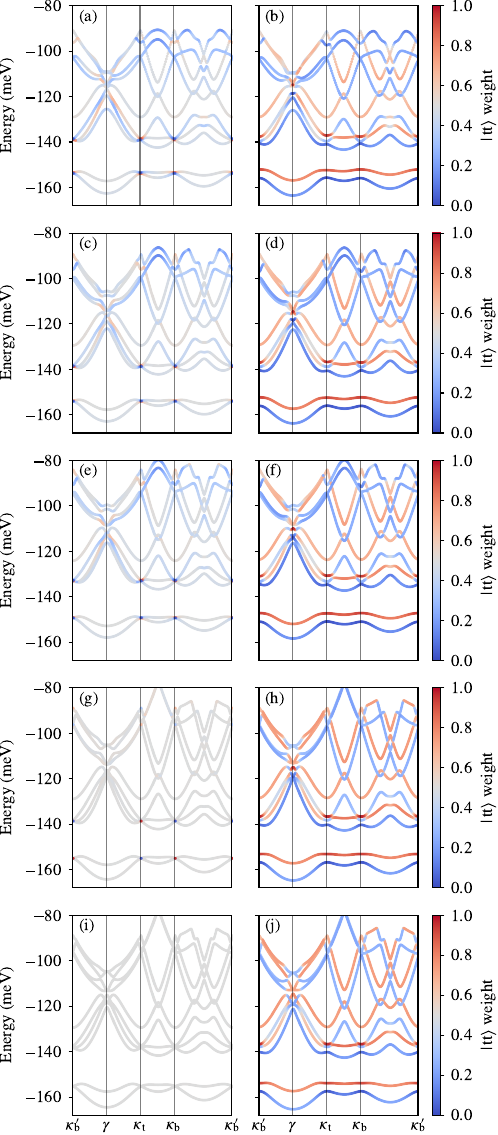}
    \caption{Comparison of exciton band structures without the electron--hole exchange interaction at \(S=0\) (left column) and \(S=4~\unit{\meV}\) (right column). (a,b) Two-body calculation; (c,d) four-state model obtained by Löwdin partitioning (Table~\ref{tab:params_4state_Green}); (e,f) four-state model obtained by projection onto bare 1s states (Table~\ref{tab:params_4state_projection}); (g,h) two-state model including second-harmonic terms (Table~\ref{tab:params_2state}); (i,j) two-state model retaining only the first-harmonic moiré potential and constant interlayer tunneling (Table~\ref{tab:params_2state_first_harmonic}). Colors indicate the \(\ket{\text{tt}}\) weight.}
    \label{fig:exciton_bands_4state_2state}
\end{figure}

The bare projection neglects the contributions of the exciton states outside the retained 1s subspace to the effective Hamiltonian. We include these contributions nonperturbatively by Löwdin partitioning \cite{lowdin1951note,lowdin1962studies} of the two-body Hamiltonian. The four-state model retains the bare 1s states of all four layer configurations, so that the excluded states are the excited relative-motion states. The two-state model retains only those of the intralayer configurations, so that the excluded states comprise the excited relative-motion states of the intralayer excitons and all interlayer exciton states. The retained states in the layer configuration \(LL'\) are the products of the COM plane waves and the bare 1s relative-motion state,
\begin{equation}
    \ket{\vb{Q}+\vb{G},LL'}\otimes\ket{l=0,m=0,LL'},
\end{equation}
and all other basis states of the single-valley two-body Hamiltonian \(\mathcal{H}_{+}\) without the exchange term form the excluded subspace. We collect the retained states as the columns of a matrix \(P\), so that \(\mathcal{H}_{\text{rr}}=P^{\dagger}\mathcal{H}_{+}P\) is the bare projected Hamiltonian in Eq.~\eqref{eq:H_moire_X}, restricted to the retained layer configurations.

Writing an eigenstate of \(\mathcal{H}_{+}\) with energy \(E\) as \(\psi=(\psi_{\text{r}},\psi_{\text{x}})\) in the retained and excluded subspaces, the eigenvalue equation reads
\begin{equation}
    \begin{aligned}
        \mathcal{H}_{\text{rr}}\psi_{\text{r}}+\mathcal{H}_{\text{rx}}\psi_{\text{x}}&=E\psi_{\text{r}}, \\
        \mathcal{H}_{\text{xr}}\psi_{\text{r}}+\mathcal{H}_{\text{xx}}\psi_{\text{x}}&=E\psi_{\text{x}}.
    \end{aligned}
\end{equation}
Eliminating \(\psi_{\text{x}}=\qty(E-\mathcal{H}_{\text{xx}})^{-1}\mathcal{H}_{\text{xr}}\psi_{\text{r}}\) gives \(\mathcal{H}_{\text{eff}}(E)\psi_{\text{r}}=E\psi_{\text{r}}\), with the effective Hamiltonian
\begin{equation}
    \mathcal{H}_{\text{eff}}(\omega)=\mathcal{H}_{\text{rr}}+\mathcal{H}_{\text{rx}}\qty(\omega I-\mathcal{H}_{\text{xx}})^{-1}\mathcal{H}_{\text{xr}},
\end{equation}
where the second term describes virtual transitions through the excluded states to all orders, since \(\mathcal{H}_{\text{xx}}\) includes the coupling among them, and renormalizes both the moiré potentials and the tunneling amplitudes. Every eigenstate with \(\psi_{\text{r}}\neq 0\) is reproduced exactly when \(\mathcal{H}_{\text{eff}}\) is evaluated at its own energy. A continuum model, however, requires energy-independent parameters. We therefore evaluate \(\mathcal{H}_{\text{eff}}\) at a single fixed \(\omega\), which is the only approximation in this construction.

Numerically, we avoid constructing \(\mathcal{H}_{\text{xx}}\) by using the equivalent Green-function form
\begin{equation}
    \mathcal{H}_{\text{eff}}(\omega)=\omega I-G_{\text{r}}^{-1}(\omega)\qc G_{\text{r}}(\omega)=P^{\dagger}\qty(\omega I-\mathcal{H}_{+})^{-1}P,
    \label{eq:H_eff_Green}
\end{equation}
which follows from Eq.~\eqref{eq:H_eff_partition} by block matrix inversion. Here, \(G_{\text{r}}\) is the full Green function restricted to the retained states, obtained as \(G_{\text{r}}=P^{\dagger}X\), where \(X\) solves \(\qty(\omega I-\mathcal{H}_{+})X=P\).

We choose \(\omega=E_{\text{1s}}^{(\text{intra})}\), the bare intralayer 1s energy, close to which the low-energy exciton bands of interest lie, and evaluate \(\mathcal{H}_{\text{eff}}\) at \(\vb{Q}=0\). The effective parameters are then read off from the matrix elements of \(\mathcal{H}_{\text{eff}}\) between the COM plane waves \(\vb{G}=0\) and \(\vb{G}'=-\vb{g}\): those within one layer configuration give the Fourier components of the effective moiré potential, and those between two layer configurations give the Fourier components of the effective interlayer tunneling. This yields the parameters in Eqs.~\eqref{eq:V_X_4state} and \eqref{eq:T_X_4state} for the four-state model, and in Eqs.~\eqref{eq:V_X_2state} and \eqref{eq:T_X_2state} for the two-state model.

The diagonal element with \(\vb{g}=0\) additionally contains the bare 1s energy and the COM kinetic energy. After subtracting them, it gives a constant energy shift \(\delta E_{LL'}^{(\text{X})}\), which arises from the level repulsion by the excluded states. In the four-state model, these shifts differ between the intralayer and interlayer configurations and thus also renormalize their energy separation, whereas in the two-state model the shift is common to both states and only produces an overall shift of the bands.

The resulting effective moiré potentials, interlayer tunneling, and diagonal energy shifts are listed in Table~\ref{tab:params_4state_Green} for the four-state model and in Table~\ref{tab:params_2state} for the two-state model. Since these parameters are extracted from the two-body Hamiltonian without the exchange term, we compare the band structures of these models with the two-body calculation without the exchange term in Fig.~\ref{fig:exciton_bands_4state_2state}, which directly tests the effective moiré potentials and interlayer tunneling. Some higher bands in the two-body calculation and the four-state models appear bluish because part of their weight is carried by interlayer excitons, which reduces the \(\ket{\text{tt}}\) weight.

The parameters listed above are evaluated at \(V_{\text{E}}=0\) and change with \(V_{\text{E}}\), since \(V_{\text{E}}\) shifts the energies of the excluded interlayer states. In particular, when an interlayer exciton is tuned toward the intralayer excitons, its downward shift is larger than at \(V_{\text{E}}=0\). The voltage offset of about \(6~\unit{\meV}\) found near the \(\ket{\text{bb}}\)--\(\ket{\text{bt}}\) resonance in Sec.~\ref{sec:topology} is therefore larger than the difference of about \(1.3~\unit{\meV}\) between the shifts of the interlayer and intralayer excitons listed in Table~\ref{tab:params_4state_Green}.

The two-body bands also reveal a subtle feature at \(\boldsymbol{\kappa}_{\text{b}}\) and \(\boldsymbol{\kappa}_{\text{t}}\). There, the lowest \(\ket{\text{bb}}\) and \(\ket{\text{tt}}\) states belong to different \(C_{3}\) symmetry sectors, which suppresses their tunneling-induced hybridization. The lowest two eigenstates therefore remain predominantly \(\ket{\text{bb}}\) and \(\ket{\text{tt}}\). Both states are nevertheless shifted down by level repulsion from the higher-energy \(\ket{\text{bt}}\) and \(\ket{\text{tb}}\) states. The electron--hole asymmetry in the moiré potentials and interlayer tunneling makes these shifts different, which opens a gap of about \(0.3~\unit{\meV}\) between the two states.

\subsection{Electron--hole exchange interaction}
\label{app:continuum_exchange}

The exchange interaction in the effective model follows directly from Eq.~\eqref{eq:exchange_element} by retaining only the bare 1s relative-motion states. Writing \(\vb{P}=\vb{Q}+\vb{G}\), the momentum-conserving exchange matrix element is
\begin{equation}
    \mathcal{X}_{L_{1}s_{1};L_{2}s_{2}}^{(\text{X})}(\vb{P})
    =
    \qty[d_{\text{1s}}^{(L_{1}L_{1},s_{1})}(\vb{P})]^{*}
    d_{\text{1s}}^{(L_{2}L_{2},s_{2})}(\vb{P})
    V_{L_{1}L_{2}}(\vb{P}),
    \label{eq:exchange_element_1s}
\end{equation}
which describes the exchange interaction between intralayer 1s excitons in layer \(L_{1}\), valley \(s_{1}\), and layer \(L_{2}\), valley \(s_{2}\), with the same COM momentum \(\vb{P}\). To evaluate \(d_{\text{1s}}^{(LL,s)}(\vb{P})\), we expand the Bloch overlap to first order in \(\vb{P}\):
\begin{equation}
    \begin{aligned}
        &~~~~d_{\text{1s}}^{(LL,s)}(\vb{P}) \\
        &=\vb{P}\vdot
        \frac{1}{\mathcal{A}}\sum_{\vb{p}}
        \widetilde{\psi}_{\text{1s}}^{(00)}(\vb{p})
        \bra{u_{\text{v}}^{(L,s)}(\vb{p})}
        \grad_{\vb{p}}
        \ket{u_{\text{c}}^{(L,s)}(\vb{p})}.
    \end{aligned}
\end{equation}

Using the two-band \(\vb{k}\vdot\vb{p}\) Hamiltonian in Eq.~\eqref{eq:H_k_dot_p}, we obtain, up to a physically irrelevant overall phase,
\begin{equation}
    \begin{aligned}
        &~~~~\bra{u_{\text{v}}^{(L,s)}(\vb{p})}
        \grad_{\vb{p}}
        \ket{u_{\text{c}}^{(L,s)}(\vb{p})}\\
        &=\frac{a_{0}t}{4E_{\vb{p}}}
        \Bigg[
            \qty(1+\frac{\Delta_{\text{g}}}{2E_{\vb{p}}})
            \qty(\vu{x}+is\vu{y})\\
        &~~~~-\qty(1-\frac{\Delta_{\text{g}}}{2E_{\vb{p}}})
            e^{2is\theta_{\vb{p}}}
            \qty(\vu{x}-is\vu{y})
        \Bigg],
    \end{aligned}
\end{equation}
where
\(E_{\vb{p}}
=\sqrt{\Delta_{\text{g}}^{2}/4+(a_{0}t)^{2}\abs{\vb{p}}^{2}}\)
and \(\theta_{\vb{p}}\) is the polar angle of \(\vb{p}\), defined by \(\vb{p}=\abs{\vb{p}}(\cos\theta_{\vb{p}},\sin\theta_{\vb{p}})\). Since \(\widetilde{\psi}_{\text{1s}}^{(00)}(\vb{p})\) is isotropic, the term proportional to \(e^{2is\theta_{\vb{p}}}\) vanishes upon angular integration. Using \(\vb{P}\vdot(\vu{x}+is\vu{y})=\abs{\vb{P}}e^{is\theta_{\vb{P}}}\), we obtain
\begin{equation}
    d_{\text{1s}}^{(LL,s)}(\vb{P})
    =
    \mathcal{D}_{\text{1s}}\abs{\vb{P}}
    e^{is\theta_{\vb{P}}}
    +O(\vb{P}^{2}),
\end{equation}
where
\begin{equation}
    \mathcal{D}_{\text{1s}}
    =
    \frac{1}{\mathcal{A}}\sum_{\vb{p}}
    \widetilde{\psi}_{\text{1s}}^{(00)}(\vb{p})
    \frac{a_{0}t}{4E_{\vb{p}}}
    \qty(1+\frac{\Delta_{\text{g}}}{2E_{\vb{p}}}).
\end{equation}

Substituting this result into the exchange matrix element in Eq.~\eqref{eq:exchange_element_1s} gives, to leading order in \(\vb{P}\) \cite{yu2014dirac,wu2015exciton,qiu2015nonanalyticity},
\begin{equation}
    \mathcal{X}_{L_{1}s_{1};L_{2}s_{2}}^{(\text{X})}(\vb{P})
    =
    \abs{\mathcal{D}_{\text{1s}}}^{2}
    \vb{P}^{2}
    V_{L_{1}L_{2}}(\vb{P})
    e^{i(s_{2}-s_{1})\theta_{\vb{P}}}.
\end{equation}
Thus, in the valley basis \(\{\ket{+\vb{K}},\ket{-\vb{K}}\}\),
\begin{equation}
    \mathcal{X}_{L_{1}L_{2}}^{(\text{X})}(\vb{P})
    =
    J_{0}\vb{P}^{2}
    V_{L_{1}L_{2}}(\vb{P})
    \mqty(
        1 & e^{-i2\theta_{\vb{P}}}\\
        e^{i2\theta_{\vb{P}}} & 1
    ),
\end{equation}
where the dimensionless exchange coefficient is
\begin{equation}
    J_{0}
    =
    \abs{\mathcal{D}_{\text{1s}}}^{2}
    =
    \abs{
        \int\frac{\dd[2]{p}}{(2\pi)^{2}}
        \widetilde{\psi}_{\text{1s}}^{(00)}(\vb{p})
        \frac{a_{0}t}{4E_{\vb{p}}}
        \qty(1+\frac{\Delta_{\text{g}}}{2E_{\vb{p}}})
    }^{2}.
    \label{eq:J0_microscopic}
\end{equation}
Using the bare 1s relative-motion wave function, we obtain \(J_{0}\approx 0.00942\). In the band-edge approximation, we replace the momentum-dependent factor in the integral by its value at \(\vb{p}=0\):
\begin{equation}
    \frac{a_{0}t}{4E_{\vb{p}}}
    \qty(1+\frac{\Delta_{\text{g}}}{2E_{\vb{p}}})
    \approx\frac{a_{0}t}{\Delta_{\text{g}}}.
\end{equation}
Using the inverse Fourier transform at \(\vb{r}=0\),
\begin{equation}
    \psi_{\text{1s}}^{(00)}(0)
    =
    \int\frac{\dd[2]{p}}{(2\pi)^{2}}
    \widetilde{\psi}_{\text{1s}}^{(00)}(\vb{p}),
\end{equation}
we obtain
\begin{equation}
    J_{0}^{(\text{edge})}
    =
    \qty(\frac{a_{0}t}{\Delta_{\text{g}}})^{2}
    \abs{\psi_{\text{1s}}^{(00)}(0)}^{2},
\end{equation}
which gives \(J_{0}^{(\text{edge})}\approx 0.0160\). The band-edge approximation overestimates the exchange interaction because it neglects the reduction of the conduction--valence coupling at finite relative momenta. We therefore use the exchange coefficient calculated without this approximation in the main text.

\section{Exciton four-level model}
\label{app:four_level}

To understand the origin of the 1s exciton doublet, we introduce a reduced four-level model for excitons at zero COM momentum, which provides a minimal description of the hybridization of the intralayer excitons. The basis states are \(\{\ket{\text{bb}},\ket{\text{tt}},\ket{\text{bt}},\ket{\text{tb}}\}\), labeled as in Sec.~\ref{sec:spectra}. Here, \(\ket{\text{bb}}\) and \(\ket{\text{tt}}\) correspond to intralayer 1s excitons, whereas \(\ket{\text{bt}}\) and \(\ket{\text{tb}}\) correspond to interlayer 1s excitons.

In this basis, the Hamiltonian of the low-energy exciton in the bilayer system can be written as
\begin{equation}
    \mathcal{H}=\mqty(E_{\text{bb}} & 0 & -t_{\text{h}} & t_{\text{e}} \\ 0 & E_{\text{tt}} & t_{\text{e}} & -t_{\text{h}} \\ -t_{\text{h}} & t_{\text{e}} & E_{\text{bt}} & 0 \\ t_{\text{e}} & -t_{\text{h}} & 0 & E_{\text{tb}})=\mqty(E_{\text{LL}} & T \\ T^{\dagger} & E_{\text{HH}}),
    \label{eq:H_4by4}
\end{equation}
with \(E_{\text{bb}}=E_{\text{intra}}-\frac{S}{2}\), \(E_{\text{tt}}=E_{\text{intra}}+\frac{S}{2}\), \(E_{\text{bt}}=E_{\text{inter}}-V_{\text{E}}\), \(E_{\text{tb}}=E_{\text{inter}}+V_{\text{E}}\); and \(E_{\text{LL}}=\mqty(\dmat{E_{\text{bb}},E_{\text{tt}}})\), \(E_{\text{HH}}=\mqty(\dmat{E_{\text{bt}},E_{\text{tb}}})\), \(T=\mqty(-t_{\text{h}} & t_{\text{e}} \\ t_{\text{e}} & -t_{\text{h}})\). Here, \(E_{\text{intra}}\) (\(E_{\text{inter}}\)) is the energy of the intralayer (interlayer) 1s exciton, \(S\) is the strain-induced splitting between the two intralayer 1s exciton states, \(V_{\text{E}}\) is the voltage shifting the two interlayer 1s exciton states by \(\mp V_{\text{E}}\), and \(t_{\text{e}}\) (\(t_{\text{h}}\)) is the interlayer tunneling amplitude for the electron (hole).

We then fit the four-level model to the experimental spectra measured at two different spots on the sample. The experimental spectra are shown in Figs.~\hyperref[fig:exciton_spectra_4level]{\ref*{fig:exciton_spectra_4level}(a)} and \hyperref[fig:exciton_spectra_4level]{\ref*{fig:exciton_spectra_4level}(c)}, and the corresponding fitted spectra, calculated with a Lorentzian broadening of \(\eta=0.5~\unit{\meV}\), are shown in Figs.~\hyperref[fig:exciton_spectra_4level]{\ref*{fig:exciton_spectra_4level}(b)} and \hyperref[fig:exciton_spectra_4level]{\ref*{fig:exciton_spectra_4level}(d)}, respectively. For both spots, the model reproduces both the dispersions and the different oscillator strengths of the two branches.

Note that the fits require the tunneling matrix elements for the electron and hole to enter the Hamiltonian with opposite signs. This minus sign is therefore written explicitly in Eq.~\eqref{eq:H_4by4}, with \(t_{\text{e}}\) and \(t_{\text{h}}\) taken to be real and positive. As shown below, the relative minus sign is essential, as it determines the correspondence between the eigenenergies and eigenstates, and hence the different oscillator strengths of the upper and lower branches.

To understand the main spectral features analytically, we further reduce the four-level Hamiltonian in Eq.~\eqref{eq:H_4by4} to an effective two-level Hamiltonian. Since \(E_{\text{inter}}-E_{\text{intra}}\gg t_{\text{e}},t_{\text{h}}\), the higher-energy interlayer 1s exciton states \(\{\ket{\text{bt}},\ket{\text{tb}}\}\) can be eliminated by Löwdin partitioning \cite{lowdin1951note,lowdin1962studies}. The resulting effective Hamiltonian in the reduced basis \(\{\ket{\text{bb}},\ket{\text{tt}}\}\) is given by
\begin{equation}
    \begin{aligned}
        &\mathcal{H}_{\text{eff}}(E)=E_{\text{LL}}+T(E\mathbb{I}-E_{\text{HH}})^{-1}T^{\dagger} \\
        &=\mqty(E_{\text{bb}}+\frac{t_{\text{h}}^{2}}{E-E_{\text{bt}}}+\frac{t_{\text{e}}^{2}}{E-E_{\text{tb}}} & -\frac{t_{\text{e}}t_{\text{h}}}{E-E_{\text{bt}}}-\frac{t_{\text{e}}t_{\text{h}}}{E-E_{\text{tb}}} \\ -\frac{t_{\text{e}}t_{\text{h}}}{E-E_{\text{bt}}}-\frac{t_{\text{e}}t_{\text{h}}}{E-E_{\text{tb}}} & E_{\text{tt}}+\frac{t_{\text{e}}^{2}}{E-E_{\text{bt}}}+\frac{t_{\text{h}}^{2}}{E-E_{\text{tb}}}) \\
        &\approx\mqty(E_{\text{bb}}-\frac{t_{\text{h}}^{2}}{\Delta_{\text{1s}}-V_{\text{E}}}-\frac{t_{\text{e}}^{2}}{\Delta_{\text{1s}}+V_{\text{E}}} & \frac{t_{\text{e}}t_{\text{h}}}{\Delta_{\text{1s}}-V_{\text{E}}}+\frac{t_{\text{e}}t_{\text{h}}}{\Delta_{\text{1s}}+V_{\text{E}}} \\ \frac{t_{\text{e}}t_{\text{h}}}{\Delta_{\text{1s}}-V_{\text{E}}}+\frac{t_{\text{e}}t_{\text{h}}}{\Delta_{\text{1s}}+V_{\text{E}}} & E_{\text{tt}}-\frac{t_{\text{e}}^{2}}{\Delta_{\text{1s}}-V_{\text{E}}}-\frac{t_{\text{h}}^{2}}{\Delta_{\text{1s}}+V_{\text{E}}}),
    \end{aligned}
    \label{eq:H_2by2}
\end{equation}
where \(\Delta_{\text{1s}}=E_{\text{inter}}-E_{\text{intra}}\) is the binding-energy difference between the interlayer and intralayer 1s excitons. We use the approximation \(\mathcal{H}_{\text{eff}}(E)\approx\mathcal{H}_{\text{eff}}(E_{\text{intra}})\) in the last step.

The off-diagonal element, which involves tunneling of both the electron and hole, defines the effective coupling
\begin{equation}
    t_{\text{eff}}=\frac{t_{\text{e}}t_{\text{h}}}{\Delta_{\text{1s}}-V_{\text{E}}}+\frac{t_{\text{e}}t_{\text{h}}}{\Delta_{\text{1s}}+V_{\text{E}}}=\frac{2\Delta_{\text{1s}}t_{\text{e}}t_{\text{h}}}{\Delta_{\text{1s}}^{2}-V_{\text{E}}^{2}}.
\end{equation}
The diagonal elements describe energy shifts arising from the level repulsion by the interlayer excitons, through tunneling of either the electron or the hole. These two energy shifts of \(\ket{\text{bb}}\) and \(\ket{\text{tt}}\) differ by \(2V_{\text{E}}(t_{\text{e}}^{2}-t_{\text{h}}^{2})/(\Delta_{\text{1s}}^{2}-V_{\text{E}}^{2})\), which is small in the regime \(V_{\text{E}}\ll\Delta_{\text{1s}}\) with comparable tunneling amplitudes \(t_{\text{e}}\sim t_{\text{h}}\). We therefore approximate them by a common downward shift, whose magnitude is given by their average,
\begin{equation}
    \delta E=\frac{t_{\text{e}}^{2}+t_{\text{h}}^{2}}{2}\qty(\frac{1}{\Delta_{\text{1s}}-V_{\text{E}}}+\frac{1}{\Delta_{\text{1s}}+V_{\text{E}}})=\frac{\Delta_{\text{1s}}(t_{\text{e}}^{2}+t_{\text{h}}^{2})}{\Delta_{\text{1s}}^{2}-V_{\text{E}}^{2}}.
\end{equation}

The effective Hamiltonian then simplifies to
\begin{equation}
    \mathcal{H}_{\text{eff}}\approx\mqty(E_{\text{intra}}-\delta E-S/2 & t_{\text{eff}} \\ t_{\text{eff}} & E_{\text{intra}}-\delta E+S/2).
    \label{eq:H_2by2_simple}
\end{equation}
At \(S=0\), its eigenenergies and eigenstates are
\begin{equation}
    E_{\pm}\approx E_{\text{intra}}-\frac{\Delta_{\text{1s}}}{\Delta_{\text{1s}}^{2}-V_{\text{E}}^{2}}(t_{\text{e}}\mp t_{\text{h}})^{2},
    \label{eq:eigenenergies_2by2}
\end{equation}
\begin{equation}
    \ket{\pm}\approx\frac{1}{\sqrt{2}}(\ket{\text{bb}}\pm\ket{\text{tt}}).
    \label{eq:eigenstates_2by2}
\end{equation}
It follows from Eq.~\eqref{eq:eigenenergies_2by2} that, as \(\abs{V_{\text{E}}}\) increases, the upper branch energy \(E_{+}\) remains nearly fixed at \(E_{\text{intra}}\), whereas the lower branch energy \(E_{-}\) decreases. Consequently, the energy splitting between the two branches increases. This enhanced energy splitting originates from the fact that increasing \(\abs{V_{\text{E}}}\) brings one of the interlayer exciton states closer in energy to the intralayer exciton states, thereby enhancing the second-order tunneling between \(\ket{\text{bb}}\) and \(\ket{\text{tt}}\) through \(\ket{\text{bt}}\) or \(\ket{\text{tb}}\).

Transforming the simplified Hamiltonian in Eq.~\eqref{eq:H_2by2_simple} to the \(\{\ket{+},\ket{-}\}\) basis, the strain term, which is diagonal in the \(\{\ket{\text{bb}},\ket{\text{tt}}\}\) basis, becomes off-diagonal, and the effective Hamiltonian takes the form
\begin{equation}
    \mathcal{H}_{\text{eff}}=\mqty(E_{+} & -S/2 \\ -S/2 & E_{-}),
    \label{eq:H_2by2_S}
\end{equation}
where \(S\) mixes the \(\ket{+}\) and \(\ket{-}\) states and gives rise to the new eigenstates
\begin{equation}
    \left\{
    \begin{aligned}
        &\ket{+}'=\cos(\theta_{\text{mix}}/2)\ket{+}-\sin(\theta_{\text{mix}}/2)\ket{-}, \\
        &\ket{-}'=\sin(\theta_{\text{mix}}/2)\ket{+}+\cos(\theta_{\text{mix}}/2)\ket{-},
    \end{aligned}
    \right.
    \label{eq:eigenstates_2by2_S}
\end{equation}
where \(\theta_{\text{mix}}=\arctan(S/(E_{+}-E_{-}))\) determines the degree of mixing between the \(\ket{+}\) and \(\ket{-}\) states.

Since the interlayer distance of t\ce{MoTe2} is negligible compared with the optical wavelength, the optical field couples to both layers with nearly the same phase. Therefore, the optically injected exciton state is the symmetric superposition \((\ket{\text{bb}}+\ket{\text{tt}})/\sqrt{2}\) of the intralayer excitons in the two layers. At \(S=0\), this state coincides with the upper-branch eigenstate \(\ket{+}\) and has no overlap with the lower-branch eigenstate \(\ket{-}\). As a result, the upper branch is optically bright, whereas the lower branch is optically dark [Fig.~\hyperref[fig:exciton_spectra]{\ref*{fig:exciton_spectra}(a)}]. For \(S\neq 0\), the eigenstates are no longer purely symmetric or antisymmetric [Eq.~\eqref{eq:eigenstates_2by2_S}]. For \(S\) not much larger than \((E_{+}-E_{-})\), the upper and lower branches remain predominantly composed of \(\ket{+}\) and \(\ket{-}\), respectively. Therefore, the upper branch still carries a larger oscillator strength and is brighter than the lower branch [Fig.~\hyperref[fig:exciton_spectra]{\ref*{fig:exciton_spectra}(b)}].

For \(S=0\), the two branches are symmetric about \(V_{\text{E}}=0\) and the energy splitting between them reaches its minimum at \(V_{\text{E}}=0\). For \(S\neq 0\), this symmetry is broken and the minimum splitting occurs at a finite voltage \(V_{\text{E}}\neq 0\). Therefore, the value of the voltage at which the splitting is minimal provides an estimate of the strain-induced splitting between the intralayer excitons in the two layers. Moreover, the value of the minimum splitting provides an estimate of the effective electron and hole tunneling amplitudes, thereby placing bounds on the parameters of the continuum model obtained from DFT calculations.

\section{Polaron calculation}
\label{app:polaron}

We first write the exciton--carrier interaction in Eq.~\eqref{eq:H_total} with the layer indices explicit, since its strength depends on whether the exciton and the carrier are in the same or opposite layers,
\begin{equation}
    \mathcal{H}_{\text{e--X}}=\frac{1}{\mathcal{A}}\sum_{L,L'}\sum_{\tilde{\vb{k}},\tilde{\vb{p}},\tilde{\vb{q}}}V_{\tilde{\vb{k}}-\tilde{\vb{p}}}^{(LL')}X_{\tilde{\vb{q}}-\tilde{\vb{k}}+\tilde{\vb{p}},L}^{\dagger}e_{\tilde{\vb{k}}L'}^{\dagger}e_{\tilde{\vb{p}}L'}X_{\tilde{\vb{q}}L},
\end{equation}
where \(L,L'\in\{\text{b},\text{t}\}\) denote the layers of the intralayer exciton (\(\ket{\text{bb}}\) or \(\ket{\text{tt}}\)) and of the carrier, respectively, and \(V_{\vb{k}}^{(LL')}\) is the momentum-space interaction potential between them. Since the variational wave function in Eq.~\eqref{eq:variational_wave_function} is defined in the band basis, we write each total momentum as a quasi-momentum plus a reciprocal lattice vector, e.g., \(\tilde{\vb{q}}=\vb{q}+\vb{G}_{\vb{q}}\), and express the plane-wave operators in terms of the band operators,
\begin{align}
    X_{\vb{q}+\vb{G},L}^{\dagger}&=\sum_{\gamma}\qty[u_{\vb{q}\gamma}^{(\text{X})}(\vb{G},L)]^{*}X_{\vb{q}\gamma}^{\dagger}, \\
    e_{\vb{k}+\vb{G},L}^{\dagger}&=\sum_{n}\qty[u_{\vb{k}n}^{(\text{e})}(\vb{G},L)]^{*}e_{\vb{k}n}^{\dagger},
\end{align}
where \(u_{\vb{q}\gamma}^{(\text{X})}(\vb{G},L)\) and \(u_{\vb{k}n}^{(\text{e})}(\vb{G},L)\) are the plane-wave components of the exciton and carrier eigenstates in layer \(L\). Substituting these relations into \(\mathcal{H}_{\text{e--X}}\) gives the interaction in terms of the band operators,
\begin{equation}
    \begin{aligned}
        \mathcal{H}_{\text{e--X}}
        &=\frac{1}{\mathcal{A}}\sum_{L,L'}\sum_{\vb{k},\vb{p},\vb{q}}\sum_{\vb{G}_{\vb{k}},\vb{G}_{\vb{p}},\vb{G}_{\vb{q}}}\sum_{\gamma,\gamma',n,n'}V_{\vb{k}-\vb{p}+\vb{G}_{\vb{k}}-\vb{G}_{\vb{p}}}^{(LL')} \\
        &~~~~~~\qty[u_{\vb{q}-\vb{k}+\vb{p},\gamma}^{(\text{X})}(\vb{G}_{\vb{q}}-\vb{G}_{\vb{k}}+\vb{G}_{\vb{p}},L)]^{*}u_{\vb{q}\gamma'}^{(\text{X})}(\vb{G}_{\vb{q}},L) \\
        &~~~~~~\qty[u_{\vb{k}n}^{(\text{e})}(\vb{G}_{\vb{k}},L')]^{*}u_{\vb{p}n'}^{(\text{e})}(\vb{G}_{\vb{p}},L') \\
        &~~~~~~X_{\vb{q}-\vb{k}+\vb{p},\gamma}^{\dagger}e_{\vb{k}n}^{\dagger}e_{\vb{p}n'}X_{\vb{q}\gamma'}.
    \end{aligned}
\end{equation}

Projecting the Schrödinger equation \(\mathcal{H}_{\text{polaron}}\ket{\Psi_{\vb{q}}}=E\ket{\Psi_{\vb{q}}}\) onto the variational subspace given by Eq.~\eqref{eq:variational_wave_function}, we obtain the coupled equations for the variational coefficients as
\begin{equation}
    \begin{aligned}
        E\psi_{\gamma}
        &=\varepsilon_{\vb{q}\gamma}^{(\text{X})}\psi_{\gamma}+\sum_{\gamma_{0}}\qty(M^{0})_{\gamma,\gamma_{0}}^{\vb{q}}\psi_{\gamma_{0}} \\
        &~~~+\sum_{\vb{k}\alpha,\vb{p}\beta,\gamma_{0}}\qty(M^{\text{ph}})_{\gamma,\gamma_{0}}^{\vb{k}\alpha,\vb{p}\beta}\psi_{\gamma_{0}}^{\vb{k}\alpha,\vb{p}\beta},
    \end{aligned}
\end{equation}
\begin{equation}
    \begin{aligned}
        E\psi_{\gamma}^{\vb{k}\alpha,\vb{p}\beta}
        &=\qty(\varepsilon_{\vb{q}-\vb{k}+\vb{p},\gamma}^{(\text{X})}+\varepsilon_{\vb{k}\alpha}^{(\text{e})}-\varepsilon_{\vb{p}\beta}^{(\text{e})})\psi_{\gamma}^{\vb{k}\alpha,\vb{p}\beta} \\
        &~~~+\sum_{\gamma_{0}}\qty(M^{0})_{\gamma,\gamma_{0}}^{\vb{q}-\vb{k}+\vb{p}}\psi_{\gamma_{0}}^{\vb{k}\alpha,\vb{p}\beta} \\
        &~~~+\sum_{\gamma_{0}}\qty(M_{\text{c}}^{\text{ph}})_{\gamma,\gamma_{0}}^{\vb{k}\alpha,\vb{p}\beta}\psi_{\gamma_{0}} \\
        &~~~+\sum_{\vb{k}_{0}\alpha_{0},\gamma_{0}}\qty(M^{\text{p}})_{\gamma,\gamma_{0}}^{\vb{k}\alpha,\vb{k}_{0}\alpha_{0}}\psi_{\gamma_{0}}^{\vb{k}_{0}\alpha_{0},\vb{p}\beta} \\
        &~~~-\sum_{\vb{p}_{0}\beta_{0},\gamma_{0}}\qty(M^{\text{h}})_{\gamma,\gamma_{0}}^{\vb{p}\beta,\vb{p}_{0}\beta_{0}}\psi_{\gamma_{0}}^{\vb{k}\alpha,\vb{p}_{0}\beta_{0}}.
    \end{aligned}
\end{equation}

The two coupled equations contain several interaction-induced matrix elements: \(M^{0}\) describes the mean-field (Hartree) potential generated by the doped carrier background; \(M_{\text{c}}^{\text{ph}}\) and \(M^{\text{ph}}\) connect the bare-exciton sector and the 1-ph sector, corresponding to particle--hole creation and annihilation processes, respectively; \(M^{\text{p}}\) and \(M^{\text{h}}\) describe scattering between the exciton and an excited particle or hole, respectively, within the 1-ph sector. The Hartree term reads
\begin{equation}
    \begin{aligned}
        &\qty(M^{0})_{\gamma,\gamma_{0}}^{\vb{q}}=\frac{1}{\mathcal{A}}\sum_{\vb{p}_{0}\beta_{0}}\sum_{L,L'}\sum_{\vb{G}_{\vb{k}},\vb{G}_{\vb{p}},\vb{G}_{\vb{q}}}V_{\vb{G}_{\vb{k}}-\vb{G}_{\vb{p}}}^{(LL')} \\
        &~~~~~~\qty[u_{\vb{q}\gamma}^{(\text{X})}(\vb{G}_{\vb{q}}-\vb{G}_{\vb{k}}+\vb{G}_{\vb{p}},L)]^{*}u_{\vb{q}\gamma_{0}}^{(\text{X})}(\vb{G}_{\vb{q}},L) \\
        &~~~~~~\qty[u_{\vb{p}_{0}\beta_{0}}^{(\text{e})}(\vb{G}_{\vb{k}},L')]^{*}u_{\vb{p}_{0}\beta_{0}}^{(\text{e})}(\vb{G}_{\vb{p}},L'),
    \end{aligned}
    \label{eq:M0}
\end{equation}
where the sum over \(\vb{p}_{0}\beta_{0}\) runs over the occupied carrier states in \(\ket{\mathcal{F}}\), and \(\qty(M^{0})_{\gamma,\gamma_{0}}^{\vb{q}-\vb{k}+\vb{p}}\) is obtained by replacing \(\vb{q}\) with \(\vb{q}-\vb{k}+\vb{p}\). The particle--hole annihilation term reads
\begin{equation}
    \begin{aligned}
        &\qty(M^{\text{ph}})_{\gamma,\gamma_{0}}^{\vb{k}\alpha,\vb{p}\beta}=\frac{1}{\mathcal{A}}\sum_{L,L'}\sum_{\vb{G}_{\vb{k}},\vb{G}_{\vb{p}},\vb{G}_{\vb{q}}}V_{\vb{p}-\vb{k}+\vb{G}_{\vb{k}}-\vb{G}_{\vb{p}}}^{(LL')} \\
        &~~~~~~\qty[u_{\vb{q}\gamma}^{(\text{X})}(\vb{G}_{\vb{q}}-\vb{G}_{\vb{k}}+\vb{G}_{\vb{p}},L)]^{*}u_{\vb{q}-\vb{k}+\vb{p},\gamma_{0}}^{(\text{X})}(\vb{G}_{\vb{q}},L) \\
        &~~~~~~\qty[u_{\vb{p}\beta}^{(\text{e})}(\vb{G}_{\vb{k}},L')]^{*}u_{\vb{k}\alpha}^{(\text{e})}(\vb{G}_{\vb{p}},L'),
    \end{aligned}
\end{equation}
and the particle--hole creation term is its Hermitian conjugate, \((M_{\text{c}}^{\text{ph}})_{\gamma,\gamma_{0}}^{\vb{k}\alpha,\vb{p}\beta}=[(M^{\text{ph}})_{\gamma_{0},\gamma}^{\vb{k}\alpha,\vb{p}\beta}]^{*}\). The particle scattering term reads
\begin{equation}
    \begin{aligned}
        &\qty(M^{\text{p}})_{\gamma,\gamma_{0}}^{\vb{k}\alpha,\vb{k}_{0}\alpha_{0}}=\frac{1}{\mathcal{A}}\sum_{L,L'}\sum_{\vb{G}_{\vb{k}},\vb{G}_{\vb{p}},\vb{G}_{\vb{q}}}V_{\vb{k}-\vb{k}_{0}+\vb{G}_{\vb{k}}-\vb{G}_{\vb{p}}}^{(LL')} \\
        &~~~~~~\qty[u_{\vb{q}-\vb{k}+\vb{p},\gamma}^{(\text{X})}(\vb{G}_{\vb{q}}-\vb{G}_{\vb{k}}+\vb{G}_{\vb{p}},L)]^{*}u_{\vb{q}-\vb{k}_{0}+\vb{p},\gamma_{0}}^{(\text{X})}(\vb{G}_{\vb{q}},L) \\
        &~~~~~~\qty[u_{\vb{k}\alpha}^{(\text{e})}(\vb{G}_{\vb{k}},L')]^{*}u_{\vb{k}_{0}\alpha_{0}}^{(\text{e})}(\vb{G}_{\vb{p}},L'),
    \end{aligned}
\end{equation}
and the hole scattering term reads
\begin{equation}
    \begin{aligned}
        &\qty(M^{\text{h}})_{\gamma,\gamma_{0}}^{\vb{p}\beta,\vb{p}_{0}\beta_{0}}=\frac{1}{\mathcal{A}}\sum_{L,L'}\sum_{\vb{G}_{\vb{k}},\vb{G}_{\vb{p}},\vb{G}_{\vb{q}}}V_{\vb{p}_{0}-\vb{p}+\vb{G}_{\vb{k}}-\vb{G}_{\vb{p}}}^{(LL')} \\
        &~~~~~~\qty[u_{\vb{q}-\vb{k}+\vb{p},\gamma}^{(\text{X})}(\vb{G}_{\vb{q}}-\vb{G}_{\vb{k}}+\vb{G}_{\vb{p}},L)]^{*}u_{\vb{q}-\vb{k}+\vb{p}_{0},\gamma_{0}}^{(\text{X})}(\vb{G}_{\vb{q}},L) \\
        &~~~~~~\qty[u_{\vb{p}_{0}\beta_{0}}^{(\text{e})}(\vb{G}_{\vb{k}},L')]^{*}u_{\vb{p}\beta}^{(\text{e})}(\vb{G}_{\vb{p}},L').
    \end{aligned}
\end{equation}

\begin{figure}
    \centering
    \includegraphics[width=1\linewidth]{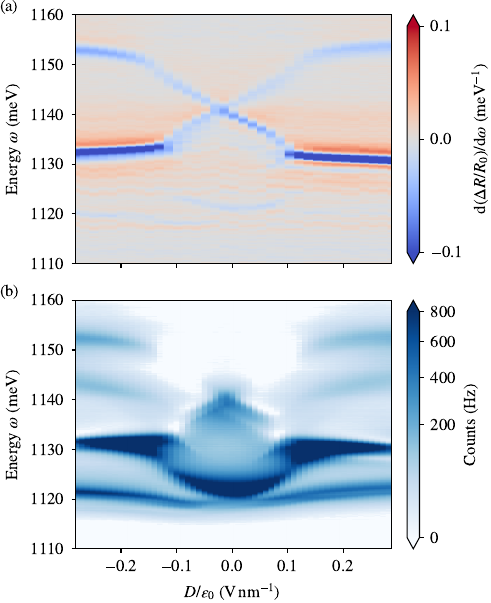}
    \caption{(a) Differentiated reflectance contrast spectra \(\dd(\Delta R/R_{0})/\dd{\omega}\), detected in the circular polarization that probes excitons in the same valley as the holes; \(R_{0}\) is the reflectance at high hole doping averaged over the displacement field \(D\). (b) Cross-linearly polarized RF spectra, which probe excitons in both valleys. Both are shown at \(\nu\approx -1\) as a function of \(D/\varepsilon_{0}\).}
    \label{fig:polaron_spectra_voltage_reflectance_rf}
\end{figure}

\begin{figure}
    \centering
    \includegraphics[width=1\linewidth]{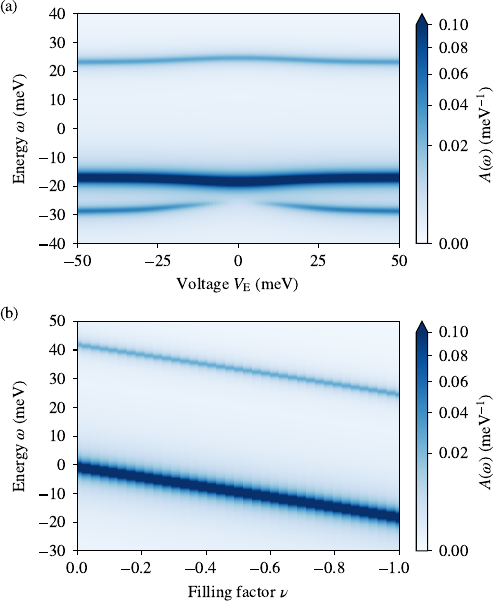}
    \caption{Calculated polaron spectra \(A(\omega)\) at \(S=0\) with only the bare-exciton sector retained in the variational wave function, (a) at \(\nu=-1\) as a function of the voltage \(V_{\text{E}}\) and (b) at \(V_{\text{E}}=0\) as a function of the filling factor \(\nu\).}
    \label{fig:polaron_spectra_0ph}
\end{figure}

We model the short-range exciton--carrier interaction by a Gaussian potential,
\begin{equation}
    V^{(LL')}(\vb{r})=-V_{0}^{(LL')}\exp(-\frac{r^{2}}{r_{\text{I}}^{2}}),
\end{equation}
where the amplitude depends on whether the exciton and the carrier are in the same or opposite layers: \(V_{0}^{(LL')}=V_{0}^{(\text{intra})}\) for \(L=L'\), \(V_{0}^{(LL')}=V_{0}^{(\text{inter})}\) for \(L\neq L'\). Transforming to momentum space, \(V_{\vb{k}}^{(LL')}=\int\dd[2]{\vb{r}}e^{-i\vb{k}\vdot\vb{r}}V^{(LL')}(\vb{r})\), gives
\begin{equation}
    V_{\vb{k}}^{(LL')}=-\pi r_{\text{I}}^{2}V_{0}^{(LL')}\exp(-\frac{k^{2}r_{\text{I}}^{2}}{4}).
\end{equation}
We use \(V_{0}^{(\text{intra})}=80~\unit{\meV}\), \(V_{0}^{(\text{inter})}=60~\unit{\meV}\), and \(r_{\text{I}}=15~\unit{\angstrom}\). The stronger intralayer interaction gives rise to the layer-dependent Hartree shifts discussed in Sec.~\ref{sec:polaron}.

The calculations are performed on a \(6\times6\) momentum grid in the MBZ, retaining the \(10\) lowest exciton bands and the \(10\) lowest carrier bands, with a Lorentzian broadening of \(\eta=1~\unit{\meV}\). Increasing the number of exciton bands or carrier bands to \(20\), or the momentum grid to \(8\times8\), shifts the main polaron resonances by less than \(0.4~\unit{\meV}\) and changes their spectral weight by less than \(4\%\).

To identify the origin of the polaron features, we also calculate the polaron spectra with only the bare-exciton sector retained in the variational wave function, i.e., with \(\psi_{\gamma}^{\vb{k}\alpha,\vb{p}\beta}=0\). The exciton then experiences only the Hartree potential of the hole background, described by the Hartree term \(M^{0}\) [Eq.~\eqref{eq:M0}].

The calculated polaron spectra at \(\nu=-1\) and \(S=0\) as a function of the voltage \(V_{\text{E}}\) are shown in Fig.~\hyperref[fig:polaron_spectra_0ph]{\ref*{fig:polaron_spectra_0ph}(a)}. The two lowest branches are the Hartree-shifted intralayer excitons, which approach each other near \(V_{\text{E}}=0\), where the lower one becomes dark. The resonance around \(23~\unit{\meV}\) is the Hartree-shifted bright moiré exciton. Retaining only the bare-exciton sector thus qualitatively reproduces the two lowest branches of the full polaron spectra in Fig.~\hyperref[fig:polaron_spectra_voltage_S2]{\ref*{fig:polaron_spectra_voltage_S2}(b)}, apart from the shift of the dark point to finite \(V_{\text{E}}\) caused by the strain there, showing that they originate primarily from the bare-exciton sector. The X-shaped feature is absent, confirming that it originates from the 1-ph sector.

The calculated polaron spectra at \(V_{\text{E}}=0\) and \(S=0\) as a function of the filling factor are shown in Fig.~\hyperref[fig:polaron_spectra_0ph]{\ref*{fig:polaron_spectra_0ph}(b)}. Both the 1s exciton and 1s moiré exciton are redshifted linearly with increasing filling, following the Hartree potential of the hole background, which is proportional to the hole density. The Hartree-shifted 1s exciton corresponds to the sloped dashed line in Fig.~\hyperref[fig:polaron_spectra_filling]{\ref*{fig:polaron_spectra_filling}(b)}, and all deviations of the full polaron spectra from the spectra shown here originate from the 1-ph sector.

Finally, we comment on the same-valley reflectance spectra in Fig.~\hyperref[fig:polaron_spectra_voltage_reflectance_rf]{\ref*{fig:polaron_spectra_voltage_reflectance_rf}(a)}. For an exciton in the same valley as the holes, phase-space filling makes its interaction with the holes in the same layer effectively repulsive \cite{smolenski2019interaction}. At large \(\abs{D}\), the holes are polarized in one layer, and the intralayer exciton in the same layer as the holes lies about \(20~\unit{\meV}\) above the one in the opposite layer. Both resonances are nearly flat in this regime, since the phase-space filling no longer changes with \(D\) once the holes are fully polarized. Reversing \(D\) moves the holes to the other layer and exchanges the roles of the two layers, so that the two branches cross near \(D=0\). The upper flat resonance also appears in the RF spectra in Fig.~\hyperref[fig:polaron_spectra_voltage_reflectance_rf]{\ref*{fig:polaron_spectra_voltage_reflectance_rf}(b)}.

\section{Experimental details}
\label{app:experimental_techniques}

The experimental data shown in this work were measured on device A of Ref.~\cite{huber2026optical}, a t\ce{MoTe2} sample (twist angle \(\theta\approx 3.5\unit{\degree}\)) encapsulated in hBN with graphite top and bottom gates. Details of the device fabrication, the optical setup, and the calibration of the hole density, filling factor \(\nu\), and displacement field \(D\) are given in Ref.~\cite{huber2026optical}. Measurements were performed in a dilution refrigerator at a base temperature of about \(15~\unit{\milli\kelvin}\) (with an electronic temperature of about \(100\)--\(200~\unit{\milli\kelvin}\)) and an out-of-plane magnetic field of \(B=2~\unit{\tesla}\) for the reflectance measurements [Figs.~\hyperref[fig:polaron_spectra_voltage_S2]{\ref*{fig:polaron_spectra_voltage_S2}(c)} and \hyperref[fig:polaron_spectra_voltage_reflectance_rf]{\ref*{fig:polaron_spectra_voltage_reflectance_rf}(a)}] and \(B=4~\unit{\tesla}\) for the RF measurements [Figs.~\hyperref[fig:exciton_spectra_4level]{\ref*{fig:exciton_spectra_4level}(a)}, \hyperref[fig:exciton_spectra_4level]{\ref*{fig:exciton_spectra_4level}(c)}, \hyperref[fig:polaron_spectra_filling]{\ref*{fig:polaron_spectra_filling}(c)}, and \hyperref[fig:polaron_spectra_voltage_reflectance_rf]{\ref*{fig:polaron_spectra_voltage_reflectance_rf}(b)}]. For both the reflectance and RF measurements, the sample was illuminated with a broadband superluminescent diode centered at \(1073~\unit{\nano\meter}\) with a nominal bandwidth of about \(88~\unit{\nano\meter}\). For the reflectance measurements, the incident light was linearly polarized and the reflected light was detected in \(\sigma^{-}\) and \(\sigma^{+}\) polarizations, corresponding to excitons in the valley opposite to and the same as the holes, respectively. For the RF measurements, excitation and detection were performed in cross-linear polarization to suppress the excitation light reflected off the sample, so the spectra probe excitons in both valleys. The collected light was dispersed in a grating spectrometer and recorded with a liquid-nitrogen-cooled InGaAs detector. The reflectance contrast is defined as \(\Delta R/R_{0}=(R-R_{0})/R_{0}\), where \(R_{0}\) is the reflectance at high hole doping averaged over \(D\), and the attractive-polaron resonance is absent at this doping. To resolve weak resonances, we plot the derivative of the reflectance contrast with respect to the photon energy \(\omega\), evaluated as a finite difference over six spectral points as described in Ref.~\cite{huber2026optical}.

\bibliography{refs}

\end{document}